\documentclass{article}
\usepackage{colm2024_conference}
\usepackage[T1]{fontenc}
\usepackage[utf8]{inputenc}
\usepackage{graphicx,booktabs,amsmath,amssymb,array,tabularx,longtable,enumitem,xurl}
\usepackage[table]{xcolor}
\usepackage{caption}
\usepackage{multirow}
\usepackage[section]{placeins}
\newcolumntype{Y}{>{\raggedright\arraybackslash}X}
\newcommand{\tcaption}[1]{\caption{#1}}
\hypersetup{pdftitle={VoiceJudge Technical Report},pdfauthor={Jingbin Hu et al.}}
\renewcommand{\today}{November 14, 2026}
\renewcommand{\ghlink}{https://github.com/ASLP-lab/VoiceJudge}
\renewcommand{\hflink}{https://huggingface.co/collections/ASLP-lab/voicejudge}
\renewcommand{\demolink}{https://aslp-lab.github.io/VoiceJudge-demo-page/}
\makeatletter
\def\@maketitle{\vbox{\hsize\textwidth
\begin{center}\includegraphics[width=.46\textwidth]{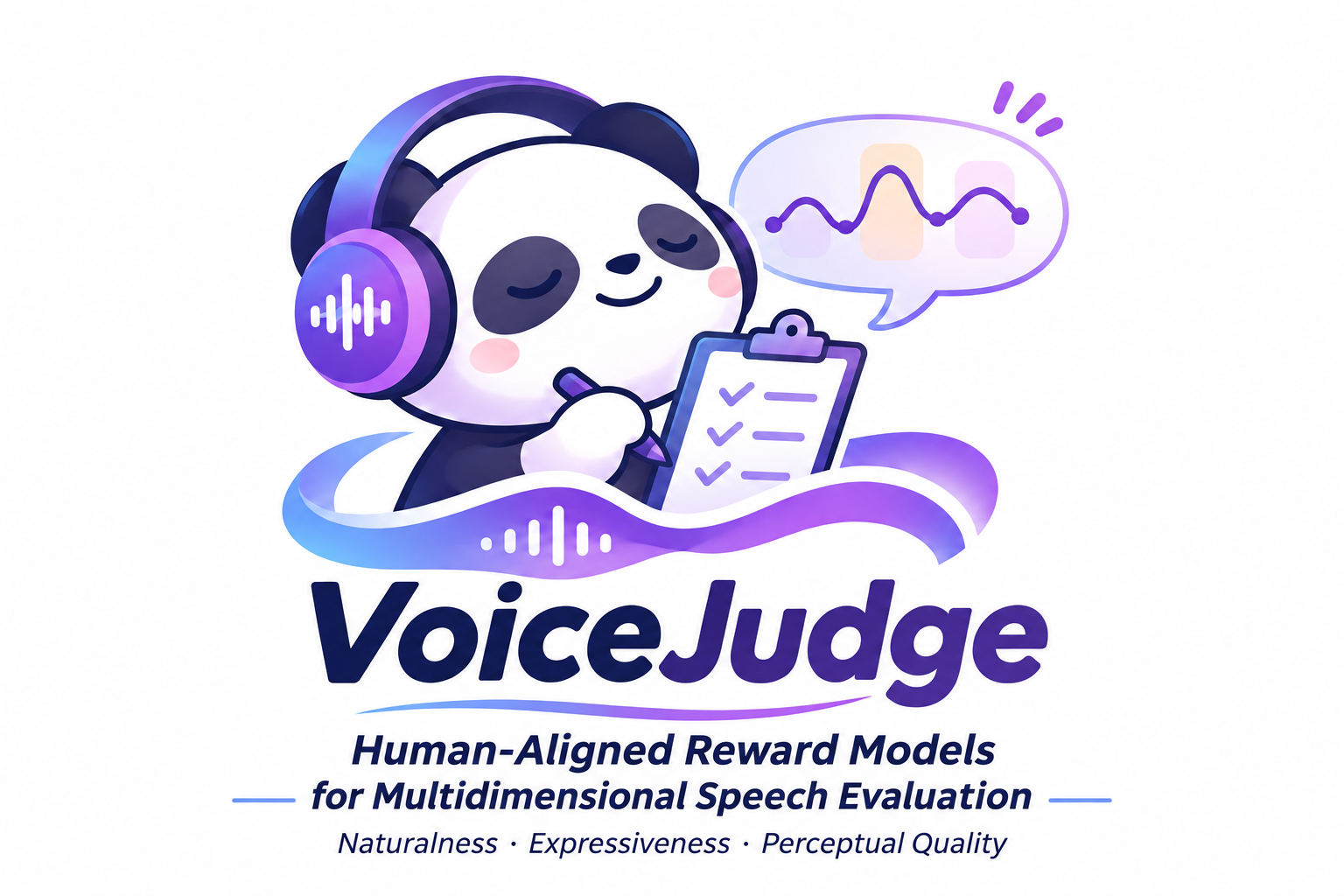}\end{center}
{\centering\Large\bfseries\@title\par}
\begin{quote}\centering\small\@author\par\end{quote}
\begin{center}\small
\github\enspace\url{\ghlink}\\[3pt]
\huggingface\enspace\url{\hflink}\\[3pt]
\demopage\enspace\url{\demolink}
\end{center}}\thispagestyle{firstpage}}
\makeatother

\title{VoiceJudge: Human-Aligned Reward Models for Multidimensional Speech Evaluation and Post-Training}
\author{Jingbin Hu$^{1,*}$, Wenkang Hou$^{1,*}$, Jianguo Zheng$^{1,*}$,
\\ Haoyu Zhang$^1$, Qirui Zhan$^1$, 
Xiaming Ren$^1$, Zihang Yang$^1$, Shengming Ling$^1$, \\ Bengu Wu$^2$, Guirong Chang$^2$, Yingying Sun$^2$, Yunxiang Chen$^3$, Houdun Liu$^3$, Su Feng$^3$, \\ Liumeng Xue$^{4,5,\dagger}$, Lei Xie$^{1,\dagger}$\\[4pt]
$^1$Audio, Speech and Language Processing Group (ASLP@NPU), School of Computer Science, Northwestern Polytechnical University\\
$^2$Yutu Zhineng\\
$^3$Shenzhen Pimei Technology Co., Ltd.\\
$^4$State Key Laboratory of Novel Software Technology, Nanjing University, Nanjing, China\\
$^5$School of Intelligence Science and Technology, Nanjing University, Suzhou, China}
\begin{document}
\maketitle
\begin{abstract}
An utterance can reproduce the intended words and speaker identity yet sound unnatural. We present VoiceJudge, a family of audio-only reward models for nine perceptual dimensions of Chinese synthesized speech. We construct 90,667 unique audio pairs by comparing candidates generated for the same text and reference voice, both within and across synthesis systems. Each model learns a dimension-specific scalar reward from pairwise preferences. On 3,256 internal naturalness comparisons, VoiceJudge agrees with listeners on 67.35\% of pairs, with higher accuracy across systems (76.40\%) than within a system (55.80\%). On 158 external pairs, it predicts 94 preferences correctly (59.49\%), compared with 91 for SpeechJudge-GRM, and selects the same utterance on every input-order reversal. In an A/B naturalness test on Qwen3-TTS, the mean listener preference for the model trained with VoiceJudge-guided group relative policy optimization was 59.2\%, with stronger preferences on difficult phrasing and narrative material. Our model will be open-sourced.

\end{abstract}
\section{Introduction}
A text-to-speech (TTS) system can reproduce every word and preserve the reference voice while placing a pause in the middle of a phrase or stressing the wrong syllable. Such differences in delivery can change how listeners interpret the same words. Transcription error and speaker similarity alone cannot capture them.

Existing approaches address different aspects of this problem. UTMOS predicts mean opinion scores (MOS) from speech \citep{saeki2022utmos}. EmergentTTS-Eval tests difficult linguistic and prosodic cases \citep{manku2025emergent}, while InstructTTSEval measures adherence to natural-language style instructions \citep{huang2025instruct}. SpeechJudge learns naturalness judgments from human preferences \citep{zhang2025speechjudge}. We ask whether separate rewards can capture different judgments about the same speech, and whether a reward trained to predict naturalness preferences can improve the speech a TTS model generates.

We introduce VoiceJudge and a Chinese dataset of 90,667 unique audio pairs generated under matched text and reference-speaker conditions. Cross-system pairs compare two generators. Within-system pairs compare two renditions by the same generator. Raters assess five general dimensions (naturalness, intelligibility, expressiveness, punctuation pauses, and intrasentential pauses) and four specialized dimensions (emphasis, syllable elision, syllable weakening, and code-switching naturalness) where applicable. We retain a separate preference for each labeled dimension. Each reward model scores one utterance at a time using a frozen Chinese HuBERT encoder \citep{hsu2021hubert} and a dimension-specific scoring head. The difference between two scores predicts which rendition listeners prefer.

On internal tests, cross-system accuracy exceeds within-system accuracy on all nine dimensions. For naturalness, the gap is 20.60 percentage points (76.40\% versus 55.80\%). On 158 external naturalness comparisons, VoiceJudge makes three more correct decisions than SpeechJudge-GRM (94 versus 91) and selects the same utterance in all 158 input-order reversals. The controlled emotion probes address a different question. Across the tested happiness intensity settings, the expressiveness model usually favors the stronger rendition, whereas the naturalness model usually favors the milder one.

We use the naturalness reward to select renditions for direct preference optimization (DPO) \citep{rafailov2023dpo} and rejection-sampling fine-tuning. The largest objective gain occurs on Llasa-1B, while changes in transcription accuracy and speaker similarity are smaller on models with low baseline error rates. We also use the reward for group relative policy optimization (GRPO) \citep{shao2024grpo} on Qwen3-TTS. In a paired naturalness test on 150 prompts, the mean listener preference for the GRPO checkpoint was 59.2\% across ten listeners.

\section{Related Work}
\paragraph{Perceptual evaluation of synthesized speech.}
UTMOS uses an ensemble that includes self-supervised speech representations to predict MOS \citep{saeki2022utmos}. Meta Audiobox Aesthetics scores speech, music, and sound along four axes covering production quality, production complexity, content enjoyment, and content usefulness \citep{audiobox}. Evaluators developed specifically for speech synthesis address linguistic and prosodic challenges \citep{manku2025emergent}, adherence to style instructions \citep{huang2025instruct}, and fine-grained diagnosis of Mandarin speech with explicit scoring criteria \citep{wang2026prism}. VoiceJudge learns a separate scalar score for each annotated dimension, allowing two renditions to be ranked differently for naturalness and expressiveness.

\paragraph{Learning from speech preferences.}
INTP constructs intelligibility preference data and studies alignment across TTS architectures \citep{zhang2025intp}. SpeechJudge pairs a human naturalness benchmark with a generative reward model \citep{zhang2025speechjudge}. Its judge processes a comparison and produces an assessment. VoiceJudge independently scores each utterance on the requested dimension. This structure lets us distinguish agreement with listeners from the stability of a decision when the two inputs are reversed.

\paragraph{Reward-guided speech generation.}
DPO uses pairs of preferred and rejected outputs to update a generator relative to a reference policy \citep{rafailov2023dpo}. Prior work has applied preference optimization to language-model-based TTS \citep{tian2024alignment,zhang2025intp}. Reward-ranked fine-tuning instead selects high-scoring outputs as supervised targets \citep{dong2023raft}. Recent work on speech generation with GRPO has also examined how optimizing a perceptual predictor affects both its target score and listener judgments \citep{park2026perception}. We use VoiceJudge for offline selection in discrete-token and continuous-latent TTS models and evaluate naturalness by listening after GRPO on Qwen3-TTS.

\section{Preference Data Construction}
\label{sec:data}
We construct comparison pairs under matched synthesis conditions, obtain dimension-specific human judgments, and use the resulting preference labels to train and evaluate separate reward models.

\subsection{Text and Reference-Speaker Data Construction}

Each synthesis input consists of a target text and a reference-speaker recording. We generate texts along two axes, application domain and linguistic subtype, using the \href{https://api-docs.deepseek.com/news/news260424/}{DeepSeek API identifier} \texttt{deepseek-v4-flash} \citep{deepseek2026v4}. The domain inventory comprises 11 contexts, including everyday communication, medical services, education, and workplace communication. Topics introduce content variation within each domain, while subtypes specify the prosodic phenomena to be elicited. We sample texts across domains and subtypes to cover punctuation pauses, unpunctuated pauses, long and complex sentence segmentation, ambiguous segmentation, repeated-word rhythm, tongue twisters, emphasis, syllable elision and weakening, and Chinese--English code-switching.

\begin{figure}[htbp]
    \centering
    \includegraphics[width=.48\textwidth]{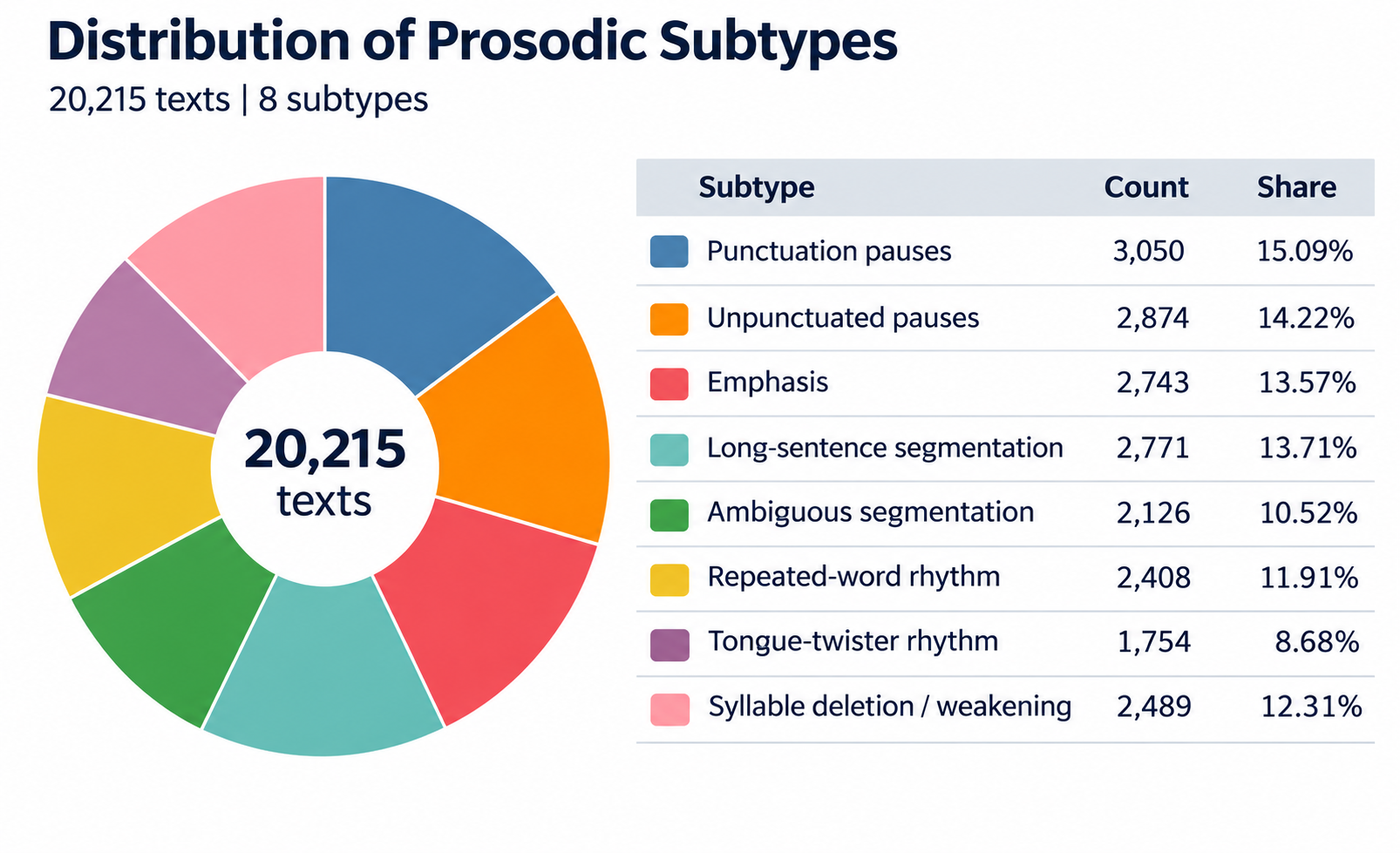}
    \hfill
    \includegraphics[width=.48\textwidth]{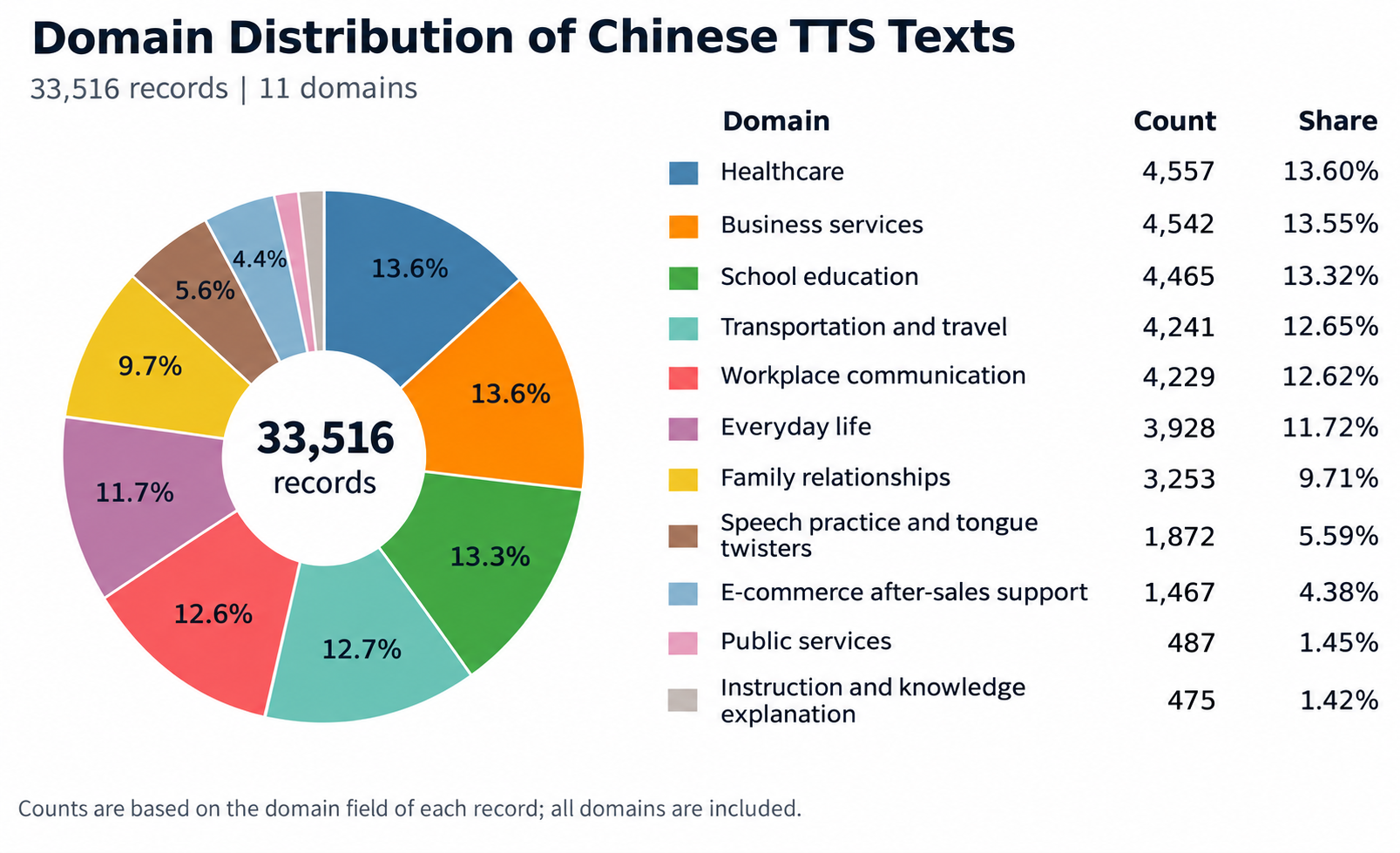}
    \caption{Text distributions used in prompt construction. The left panel groups 20,215 texts by prosodic subtype. The right panel groups 33,516 records by application domain. Percentages use the total for each panel.}
    \label{fig:text-distributions}
\end{figure}

Text subtypes determine which prosodic phenomena are tested, while scoring dimensions determine what annotators rate. All items are rated on the applicable general dimensions. Some subtypes also receive a specialized rating. For emphasis items, for example, raters judge whether the emphasis falls in the intended place. Thus, a single comparison can receive ratings on several dimensions.

Each item stores the unmarked text (\texttt{raw\_text}) and a version with markers for intended pauses, emphasis, and other prosodic cues (\texttt{marked\_text}). The synthesis model receives only \texttt{raw\_text} and the reference-speaker recording. Annotators can consult \texttt{marked\_text} when scoring the generated speech. 

We draw reference recordings from internal data and Emilia-Large, the expanded release of the Emilia corpus \citep{he2024emilia,amphion2025large}. Two annotators independently review each recording in different randomized orders, assess its suitability as a reference, and document perceived gender, approximate age, accent, background noise, and recording distortion. We use these observations to retain a range of speakers and recording conditions. We exclude recordings with overlapping voices, an indistinct target voice, or severe noise or distortion. During independent review, annotators have no access to each other's decisions or automatic quality tags. The resulting reference library contains 360 recordings for subsequent speech synthesis.

\subsection{Candidate Generation and Pair Sampling}

We generate speech with six TTS systems. They comprise OmniVoice \citep{zhu2026omnivoice}, Qwen3-TTS \citep{hu2026qwen3tts}, VoxCPM2 \citep{zhou2026voxcpm2}, PilotTTS \citep{li2026pilottts}, dots.tts \citep{lian2026dotstts}, and X-Voice \citep{xu2026xvoice}. For each input, all systems receive the same text and reference audio. Each system generates approximately 10 candidates using different decoding settings, such as temperature, top-$p$, top-$k$, or guidance strength, where supported. We transcribe each candidate with Qwen3-ASR \citep{shi2026qwenasr} and use character error rate to filter out candidates with substantial transcription errors.

\subsection{Annotation Schema and Rater Management}
Table~\ref{tab:dimensions} defines the nine dimensions. General dimensions apply to every pair. Specialized dimensions apply when the text and task support the corresponding judgment. 

\begin{table}[htbp]
\centering\small
\tcaption{Dimension-specific annotation targets. The last four dimensions apply only to relevant texts.}
\label{tab:dimensions}
\begin{tabularx}{\linewidth}{@{}p{.24\linewidth}Y@{}}
\toprule
Dimension & Judgment target \\
\midrule
Punctuation pauses & Whether pauses at punctuation marks sound natural in duration, without being too long or too short.\\
Intrasentential pauses & Whether pauses within a sentence sound natural, and whether unnatural breaks occur between characters.\\
Intelligibility & Whether characters are clearly pronounced and the utterance is easy to understand.\\
Naturalness & Whether the overall delivery sounds natural and human-like, without unnatural exaggeration or an artificial speaking style.\\
Expressiveness & Whether the delivery has appropriate intonational variation and conveys the emotion expressed in the text.\\
\midrule
Emphasis & Whether the intended phrases are appropriately emphasized.\\
Syllable elision & Whether syllables are omitted or merged appropriately in colloquial speech.\\
Syllable weakening & Whether syllables are reduced appropriately while remaining audible.\\
Code-switching naturalness & Whether pronunciation and transitions between Chinese and English sound natural. \\
\bottomrule
\end{tabularx}
\end{table}

\begin{figure}[htbp]
    \centering
    \includegraphics[width=\linewidth]{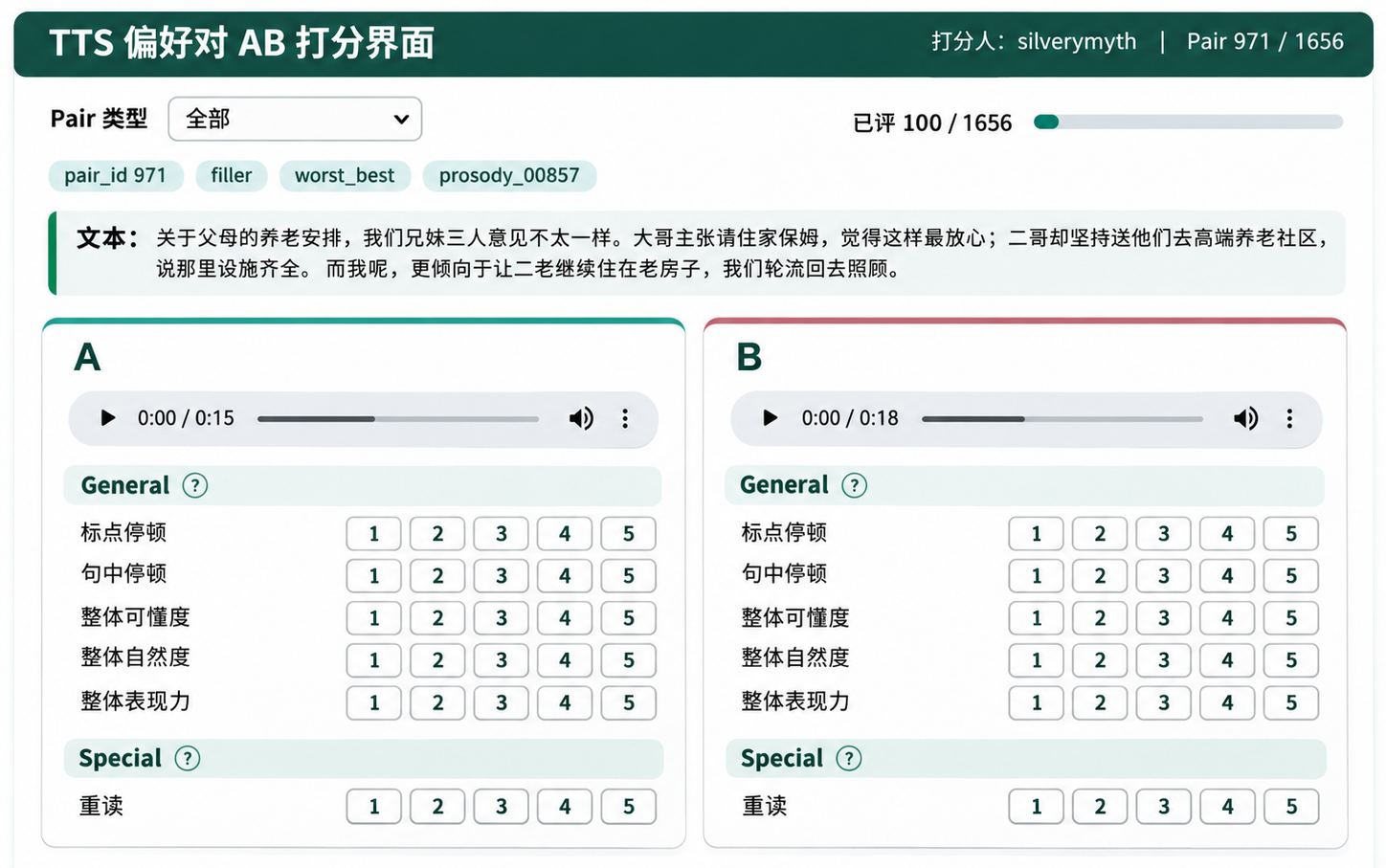}
    \caption{Illustrative reconstruction of the A/B annotation interface. Each utterance is rated on a five-point scale for each applicable dimension. The example shows five general dimensions and the specialized emphasis dimension. Scores are interpreted only within the displayed pair.}
    \label{fig:annotation-interface}
\end{figure}

\paragraph{Pair-relative scoring.}
Two trained raters independently listen to both utterances and assign each utterance an integer score from 1 to 5 for each applicable dimension, using the interface illustrated in Figure~\ref{fig:annotation-interface}. Neither rater sees the other's scores. They can view both raw and marked text. We ask raters to judge each dimension separately and to set aside personal preferences about voice timbre. The same rater can prefer one utterance for naturalness and the other for expressiveness. The five-point ratings are relative to the other utterance in the same preference pair. They have statistical meaning only within that pair and for the dimension being assessed, reflecting dimension-specific perceptual differences between the two utterances. We use only within-pair differences to derive preferences. Raw scores from different pairs do not share a calibrated scale and are not directly comparable as absolute quality ratings.

\begin{figure}[htbp]
    \centering
    \includegraphics[width=.68\linewidth]{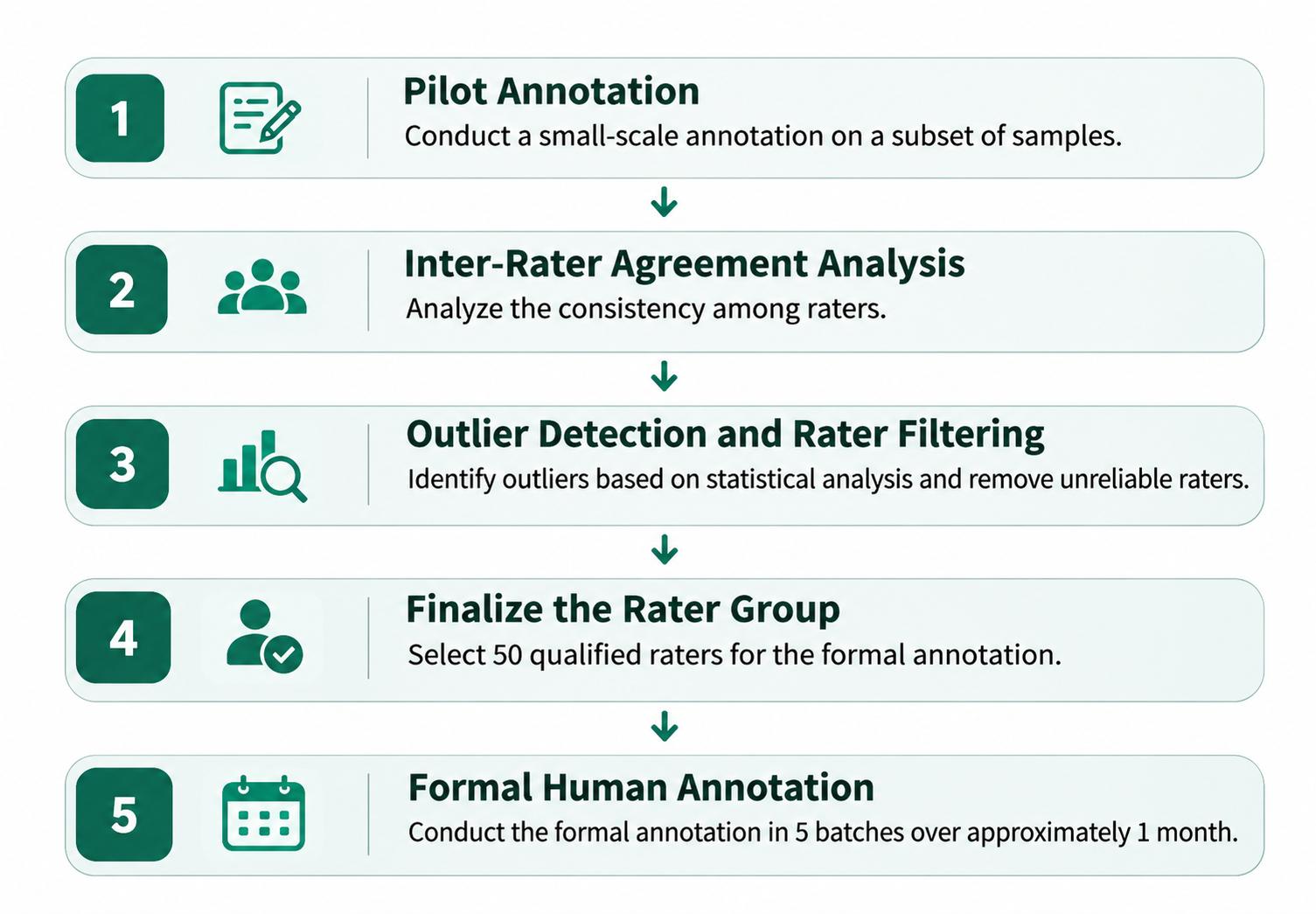}
    \caption{Rater screening and formal annotation workflow: pilot annotation, inter-rater agreement analysis, statistical outlier detection and screening, selection of 50 raters, and formal annotation in five batches over approximately one month.}
    \label{fig:rater-screening}
\end{figure}

\paragraph{Rater screening and formal annotation.}
Raters complete training followed by a pilot annotation task consisting of 50 utterance pairs, including control samples with deliberately introduced anomalies. We statistically analyze inter-rater agreement on the pilot annotations to identify outlying rating behavior and screen out unreliable raters. We review whether raters identify these anomalies, whether they assign nearly identical scores across items, and whether their ratings distinguish between the two utterances in each pair. We also examine submission times and, where available, playback-completion logs to identify cases in which raters may not have listened to the full recordings. Raters receive feedback and are asked to rescore affected items when incomplete listening is suspected. Those who repeatedly fail to identify control anomalies and show poor agreement on regular items are replaced. After screening, the final pool consists of 50 raters. Formal annotation is conducted in five batches over approximately one month. Figure~\ref{fig:rater-screening} summarizes the screening and formal annotation procedure.

\subsection{Annotation Consistency Check and Preference Label Construction}

For each utterance pair $p$, rater $r$, and applicable dimension $d$, we define the raw score difference as
\[
v_{prd}=s^B_{prd}-s^A_{prd}.
\]
Positive values indicate a preference for B, negative values indicate a preference for A, and zero indicates a tie.

To account for each rater's historical tendency to favor A or B, we center their score differences on the historical median for that dimension,
\[
b_{rd}=\operatorname{Median}_{p'\in\mathcal{H}_r}(v_{p'rd}),
\qquad
\widetilde v_{prd}=v_{prd}-b_{rd},
\]
where $\mathcal{H}_r$ denotes the historical reference comparisons for rater $r$. We quantify disagreement between the raters using
\[
\delta_{pd}=\widetilde v_{p1d}-\widetilde v_{p2d}.
\]
The absolute value $|\delta_{pd}|$ summarizes the remaining disagreement on that dimension. We use this quantity to describe annotation consistency. We derive the final preference labels from the raw score differences.

\begin{figure}[htbp]
    \centering
    \includegraphics[width=\linewidth]{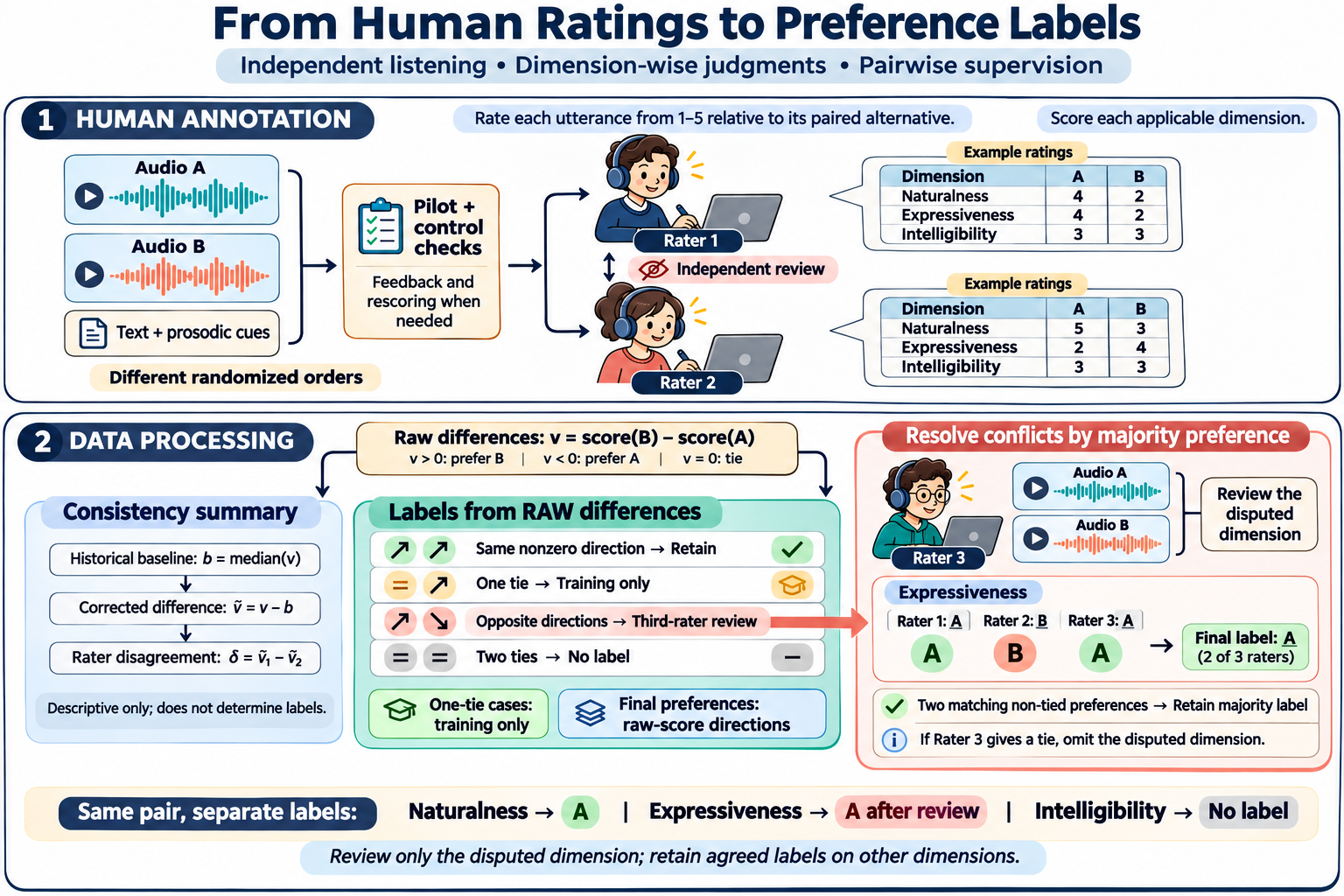}
    \caption{Human annotation and dimension-wise preference label construction. Conflicting preferences are reviewed by a third rater, and the preference supported by two raters is retained.}
    \label{fig:annotation-workflow}
\end{figure}

Figure~\ref{fig:annotation-workflow} illustrates the annotation and
preference-label construction process. We apply the following rules separately to each applicable dimension.
\begin{enumerate}
    \item If both raters give nonzero score differences with the same sign, we retain their agreed preference.
    \item If one rater gives a tie and the other expresses a preference, we retain the non-tied preference for training only.
    \item If the two raters express opposite preferences on a dimension,
    a third rater reviews both utterances on that dimension.
    We retain the preference supported by two of the three raters.
    If the third rater gives a tie, the conflict remains unresolved, and no label is assigned for that dimension.    
    \item If both raters give ties, no preference label is assigned.
\end{enumerate}

Internal development and test labels require at least two non-tied judgments in the same direction, including third-rater review where a conflict is resolved. Training may additionally use the single-rater-tie labels described above. An unresolved conflict or double tie on one dimension leaves agreed preferences on other dimensions intact. 

\subsection{Final Dataset}

The final dataset contains 90,667 unique audio pairs, comprising
57,982 cross-system (\emph{inter}) pairs and 32,685 within-system
(\emph{intra}) pairs. The five general dimensions assess naturalness,
intelligibility, expressiveness, punctuation pauses, and
intrasentential pauses. Four specialized dimensions assess emphasis,
syllable elision, syllable weakening, and code-switching naturalness on relevant
texts.

Table~\ref{tab:splits} reports the number of labeled pairs for each
dimension in the training, development, and test splits after
excluding pairs for which both annotators indicated a tie.

\begin{table}[htbp]
\centering\small
\tcaption{Number of preference pairs by dimension in the multidimensional speech preference dataset.}
\label{tab:splits}
\begin{tabular}{@{}lrrr@{}}
\toprule
Dimension & Train & Dev & Test \\
\midrule
Naturalness & 62,191 & 3,255 & 3,256 \\
Expressiveness & 58,133 & 2,488 & 2,488 \\
Intelligibility & 58,185 & 1,692 & 1,692 \\
Punctuation pauses & 59,030 & 2,010 & 2,010 \\
Intrasentential pauses & 58,795 & 2,388 & 2,388 \\
\midrule
Emphasis & 6,786 & 268 & 268 \\
Syllable elision & 4,191 & 126 & 126 \\
Syllable weakening & 4,137 & 138 & 138 \\
Code-switching naturalness & 4,354 & 204 & 204 \\
\bottomrule
\end{tabular}
\end{table}

The same audio pair can contribute labels to several dimensions, so dimension-level counts must not be summed as unique pairs. Of the naturalness training pairs, 4,724 inherit their labels from human-labeled parent comparisons. These pairs contribute training examples without additional independent judgments. The reported splits are pair-disjoint and do not by themselves establish separation by audio, text, speaker, or generator.

\section{Dimension-Specific Reward Models}
\subsection{Audio Encoding and Reward Modeling}
\begin{figure}[htbp]
    \centering
    \includegraphics[width=\linewidth]{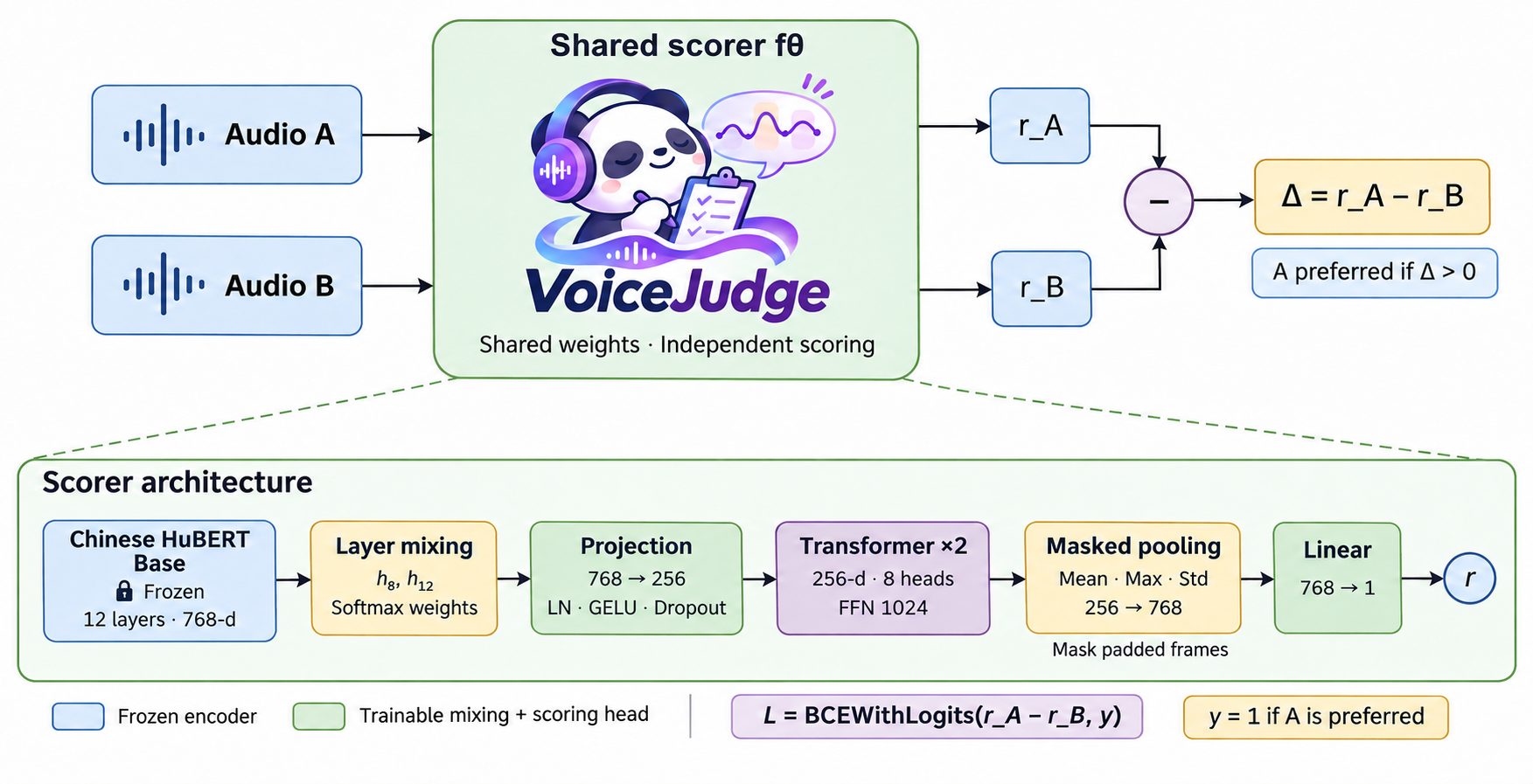}
    \caption{Architecture of VoiceJudge. A shared network independently assigns a scalar reward to each utterance, and the reward difference predicts the A/B preference. The scorer combines a frozen Chinese HuBERT encoder with trainable layer mixing, projection, Transformer layers, masked statistics pooling, and a linear reward head.}
    \label{fig:reward-model}
\end{figure}

For dimension $d$, the same scoring function $r_{\theta_d}(x)$ processes both utterances in a pair (Figure~\ref{fig:reward-model}). Each call takes a single waveform as input. 

\paragraph{Speech encoding and layer fusion.}
Waveforms are converted to mono, resampled to 16~kHz, and normalized
according to the feature extractor. Each complete waveform is passed
through a frozen Chinese HuBERT Base encoder without padding. HuBERT and its Chinese pretrained variants are described by \citet{hsu2021hubert} and \citet{guo2022chinese}, respectively. For each dimension, we mix the selected hidden states using learned weights,
\begin{equation}
H_d=\sum_{\ell\in\mathcal I_d}\alpha_\ell H^{(\ell)},
\qquad
\alpha_\ell=
\frac{\exp(a_\ell)}
{\sum_{j\in\mathcal I_d}\exp(a_j)},
\end{equation}
where $\mathcal I_d$ denotes the layers selected for dimension $d$.
The layer logits $a_\ell$ are initialized to zero, giving equal
initial weights.

\paragraph{Reward modeling and utterance scoring.}
The fused frame features pass through a linear projection,
LayerNorm, GELU, and dropout, followed by a two-layer pre-norm
Transformer encoder \citep{vaswani2017attention} with eight attention heads and a feed-forward width
of 1,024. The input HuBERT features already contain contextual and
positional information.

We then compute the mean, maximum, and population standard
deviation over valid frames, excluding padding. The variance
is floored at $10^{-5}$ before taking its square root.
We concatenate the three statistics and map them to a scalar reward with a bias-free linear layer.

\paragraph{Model configuration.}
The reported naturalness configuration combines HuBERT hidden states 8 and 12
and projects the fused 768-dimensional features to 256 dimensions.
Statistics pooling produces a 768-dimensional utterance
representation, which is mapped to one scalar reward.
Projection and pooling dropout are both 0.5, while Transformer
dropout is 0.1. This configuration contains 1,778,178 trainable
parameters, excluding the frozen HuBERT encoder. 

\subsection{Preference Objective and Training Details}
For each labeled training pair $p$ on dimension $d$, we encode a preference for $A$ as $y_{pd}=+1$ and a preference for $B$ as $y_{pd}=-1$. Thus a negative raw difference $s^B-s^A$ in Section~\ref{sec:data} corresponds to a vote for $A$. Let $\mathcal{P}_d$ be the labeled training pairs for dimension $d$, with $N_d=|\mathcal{P}_d|$. The equivalent binary target in Figure~\ref{fig:reward-model} is $(y_{pd}+1)/2$. We minimize the Bradley--Terry logistic loss \citep{bradley1952paired},
\begin{equation}
\Delta_{pd}=r_{\theta_d}(x_A)-r_{\theta_d}(x_B),\qquad
\mathcal L_d=-\frac{1}{N_d}\sum_{p\in\mathcal{P}_d}\log\sigma(y_{pd}\Delta_{pd}).
\label{eq:bt}
\end{equation}

We train the naturalness model with AdamW \citep{loshchilov2019adamw}, a constant learning rate of
$5\times10^{-5}$ and a weight decay of 0.01. We use the checkpoint from epoch 7.

At inference, deterministic scoring gives $\Delta(x_B,x_A)=-\Delta(x_A,x_B)$. If the scores differ, reversing the input order preserves the identity of the higher-scoring utterance. We evaluate agreement with human preferences separately.

\section{Evaluation}

\subsection{Metrics and Evaluation Conditions}

For tests with directional human labels, strict accuracy is the proportion of all pairs for which the judge selects the listener-preferred utterance. A tie or an invalid response counts as an error. We report accuracy separately for cross-system (\emph{inter}) and within-system (\emph{intra}) pairs. Overall accuracy pools the decisions on all pairs. We give the two pair types equal weight when computing macro accuracy,
\begin{equation}
\operatorname{Acc}_{\rm macro}
=\frac{\operatorname{Acc}_{\rm inter}
+\operatorname{Acc}_{\rm intra}}{2}.
\end{equation}
Uniform random selection between A and B has expected accuracy of 50\%. As a descriptive reference, the majority-direction baseline always selects the more frequent reference label in the relevant test set or subgroup. Internal test labels follow Section~\ref{sec:data} and require at least two non-tied judgments in the same direction. Section~\ref{sec:judges} describes the external set. The controlled probes below use prespecified acoustic or expressive preferences as pseudo-labels. All differences reported here are descriptive.

\subsection{Predicting Human Preferences Across Nine Dimensions}
Table~\ref{tab:main} reports selected-checkpoint results on each dimension's own test set. Naturalness reaches 67.35\% overall and 66.10\% macro accuracy, with 1,395/1,826 correct inter and 798/1,430 correct intra decisions. For the other eight dimensions, the test sets contain equal numbers of inter and intra pairs, so overall and macro accuracy coincide. Across all nine dimensions, inter accuracy consistently exceeds intra accuracy, indicating that same-system preference discrimination remains more challenging under the current evaluation protocol.

\begin{table}[htbp]
\centering
\small
\tcaption{Strict preference accuracy on pair-disjoint internal test sets. Accuracy entries are percentages. Overall accuracy weights each pair equally. Macro accuracy weights the two pair types equally. The two metrics coincide for all dimensions except naturalness because the other eight test sets are balanced by pair type.}
\label{tab:main}
\begin{tabular}{@{}lrrrrr@{}}
\toprule
Dimension & Test pairs & Overall & Inter & Intra & Macro\\
\midrule
Naturalness & 3,256 & 67.35 & 76.40 & 55.80 & 66.10\\
Intelligibility & 1,692 & 63.48 & 73.52 & 53.43 & 63.48\\
Expressiveness & 2,488 & 63.59 & 71.86 & 55.31 & 63.59\\
Punctuation pauses & 2,010 & 65.82 & 76.52 & 55.12 & 65.82\\
Intrasentential pauses & 2,388 & 65.08 & 74.79 & 55.36 & 65.08\\
\midrule
Emphasis & 268 & 57.84 & 67.16 & 48.51 & 57.84\\
Syllable elision & 126 & 53.17 & 63.49 & 42.86 & 53.17\\
Syllable weakening & 138 & 52.90 & 60.87 & 44.93 & 52.90\\
Code-switching naturalness & 204 & 70.10 & 76.47 & 63.73 & 70.10\\
\bottomrule
\end{tabular}
\end{table}

The majority-direction baselines are 66.92\% for naturalness inter pairs and 54.90\% for intra pairs. The 55.80\% intra result is close to that reference, limiting the evidence for fine-grained same-system discrimination.

For both pause dimensions, accuracy is approximately 75--77\% across systems and 55\% within a system. The present models appear more sensitive to cross-system differences than to subtle repeated-generation differences. Limited data availability may also contribute to the weaker performance on emphasis, syllable elision, and syllable weakening, particularly for intra-system comparisons. Although code-switching naturalness reaches 70.10\% macro accuracy, its test set contains only 204 pairs, so performance across these specialized dimensions should be interpreted cautiously.

\subsection{Controlled Acoustic and Emotion Probes}

We evaluate the naturalness and expressiveness reward models
in scenarios aligned with their respective evaluation objectives.
The naturalness reward model is evaluated on speech-rate
variation, localized noise, clipping, and shortened pauses,
while the expressiveness reward model is evaluated on
strong-emotion comparisons.
Each scenario contains 300 pairs.
The evaluation uses 300 unseen texts, 20 unseen reference
speakers, and 10 seen speakers.
Emotion-related samples are generated using
IndexTTS2 \citep{zhou2025indextts2}, while the remaining
scenarios use VoxCPM2 \citep{zhou2026voxcpm2}.

\paragraph{Scenario construction.}
We construct paired speech samples with specific acoustic
or expressive variations.
We vary speech rate using FFmpeg's \href{https://ffmpeg.org/ffmpeg-filters.html#atempo}{\texttt{atempo} filter}, which changes the tempo globally or locally
without intentional pitch modification.
Strong-emotion pairs compare ordinary IndexTTS2 generation
(\texttt{emo\_vector=None}) with generation at emotion
intensity 1.0, including 100 pairs each for happiness,
anger, and sadness.
For localized noise, synthetic hiss is added to a 250\,ms
or 500\,ms segment at the beginning, middle, or end of
the audio, with a target SNR of 24\,dB.
Clipping is applied to a 600\,ms active segment in the middle
of the audio, with clipping ratios of 20\% or 35\%.
Pause shortening reduces internal pauses to approximately
50\,ms in 294 samples and approximately 20\,ms in the
remaining six samples.

\paragraph{Metrics and evaluation protocol.}
We assign pseudo-labels according to the evaluation objective
of each scenario.
For the four naturalness scenarios, the pseudo-labels favor
the ordinary, unmodified version over the corresponding
acoustic variant.
For the strong-emotion scenario, they favor the emotionally
expressive version over ordinary speech, based on the prior
that stronger emotional expression represents a higher
level of expressiveness.
We evaluate each pair using the reward model corresponding
to its target dimension.

Table~\ref{tab:probes} reports pseudo-label agreement scores
on a 0--100 scale, defined as the percentage of pairs for
which the model's predicted preference matches the
corresponding pseudo-label.
Higher scores indicate stronger alignment with the
specified preference priors.
These pseudo-labels reflect evaluation assumptions rather
than human-verified quality judgments.

For comparison, we evaluate SpeechJudge-GRM \citep{zhang2025speechjudge} with ten judgments per audio pair, five in the original input order (AB) and five in the reversed order (BA).
We average the outputs separately for each order and map
the resulting preferences back to the corresponding audio
samples.
Table~\ref{tab:probes} also reports order consistency,
the fraction of pairs with a directional choice under both orders for which SpeechJudge-GRM selects the same utterance. The last column gives the counts used for this calculation.

\begin{table}[htbp]
\centering
\small
\tcaption{Scenario-wise evaluation across reward dimensions.
VoiceJudge uses the naturalness model for speech-rate
variation, localized noise, clipping, and shortened pauses,
and the expressiveness model for strong emotion.
Agreement scores are reported on a 0--100 scale against
scenario-specific pseudo-labels.
GRM consistency gives order-consistent pairs over pairs with a directional choice in both orders.}
\label{tab:probes}

\begin{tabularx}{\linewidth}{@{}Xcccc@{}}
\toprule
Condition & Pairs &
VoiceJudge &
GRM &
\shortstack{GRM consistency\\(pairs, \%)} \\
\midrule
Rate change
& 300 & \textbf{97.00} & 73.33 & 45.5 \\
Strong emotion
& 300 & \textbf{98.00} & 97.33 & 94.0 \\
Localized noise
& 300 & \textbf{80.00} & 49.33 & 15.1 \\
Clipping
& 300 & \textbf{99.33} & 48.00 & 14.5 \\
Shortened pauses
& 300 & \textbf{83.67} & 69.00 & 29.7 \\
\bottomrule
\end{tabularx}
\end{table}

\paragraph{Scenario-wise agreement.}
As shown in Table~\ref{tab:probes}, the naturalness reward
model achieves agreement scores of 97.00 for speech-rate
variation, 80.00 for localized noise, 99.33 for clipping,
and 83.67 for shortened pauses.
It exceeds SpeechJudge-GRM in all four naturalness scenarios,
with gains of 23.67, 30.67, 51.33, and 14.67 points,
respectively.
The largest differences are for clipping and localized noise, for which SpeechJudge-GRM selects the unmodified rendition on 48.00\% and 49.33\% of pairs, respectively.

For strong-emotion comparisons, the expressiveness reward
model achieves an agreement score of 98.00, compared with
97.33 for SpeechJudge-GRM.
Here the pseudo-label favors the more intense rendition. In the four acoustic probes it favors the unmodified rendition.

\paragraph{Order consistency of SpeechJudge-GRM.}
SpeechJudge-GRM exhibits substantial variation in order
consistency across scenarios.
Consistency is only 15.1\% for localized noise and 14.5\%
for clipping, indicating that its preferred audio frequently
changes when the input order is reversed.
Speech-rate variation and shortened pauses also show
limited consistency, at 45.5\% and 29.7\%, respectively.
In contrast, consistency reaches 94.0\% for strong emotion,
indicating substantially more stable preferences in this
scenario.

\subsection{Naturalness and Expressiveness Under Changes in Emotional Intensity}

We examine whether the naturalness and expressiveness reward
models exhibit distinct preferences when evaluating the same
speech pairs with different emotional intensities.
We construct these pairs using IndexTTS2 \citep{zhou2025indextts2},
generating ordinary speech with \texttt{emo\_vector=None}
and emotional speech at specified intensity settings.
The happiness-intensity evaluation contains 1,000 pairs covering
all ten pairwise comparisons among ordinary speech and
happiness intensity settings of 0.4, 0.6, 0.8, and 1.0,
with 100 pairs per comparison.
We also examine both rewards on the strong-emotion comparison (intensity 1.0 versus ordinary speech), with 100 pairs each for happiness, anger, and sadness.

For this evaluation, we assume that increasing emotional
intensity corresponds to a higher level of expressiveness,
with ordinary speech treated as the baseline.
We use this prior to assign pairwise pseudo-labels favoring
the higher-intensity or strong-emotion version.
Tables~\ref{tab:happyintensity} and \ref{tab:strongemotion}
report each model's preference agreement rate with these
pseudo-labels.
Applying the same expressiveness-oriented pseudo-labels to
both reward dimensions allows us to examine whether the
models exhibit distinct preference patterns.
These rates measure alignment with the assumed expressiveness
ordering rather than human-verified quality.
Lower agreement by the naturalness model therefore indicates
a difference in preference, not necessarily an error in
naturalness assessment.

\begin{table}[htbp]
\centering
\small
\tcaption{Preference agreement with expressiveness-oriented
pseudo-labels across happiness intensity settings, in percent.
Each comparison contains 100 pairs.
Headers show lower $\rightarrow$ higher intensity, with
pseudo-labels favoring the version on the right.
``Ord.'' denotes ordinary speech.
The rates summarize model choices.}
\label{tab:happyintensity}

\setlength{\tabcolsep}{2.5pt}
\resizebox{\linewidth}{!}{%
\begin{tabular}{@{}l*{11}{c}@{}}
\toprule
& \multicolumn{4}{c}{Ordinary vs.\ emotional speech}
& \multicolumn{6}{c}{Lower vs.\ higher emotional intensity}
& \\
\cmidrule(lr){2-5}
\cmidrule(lr){6-11}
Reward model
& $\mathrm{Ord.}\!\rightarrow\!0.4$
& $\mathrm{Ord.}\!\rightarrow\!0.6$
& $\mathrm{Ord.}\!\rightarrow\!0.8$
& $\mathrm{Ord.}\!\rightarrow\!1.0$
& $0.4\!\rightarrow\!0.6$
& $0.4\!\rightarrow\!0.8$
& $0.4\!\rightarrow\!1.0$
& $0.6\!\rightarrow\!0.8$
& $0.6\!\rightarrow\!1.0$
& $0.8\!\rightarrow\!1.0$
& Overall \\
\midrule
Naturalness
& 35.00 & 20.00 & 9.00 & 6.00
& 24.00 & 7.00 & 3.00 & 13.00 & 5.00 & 26.00
& 14.80 \\
Expressiveness
& 90.00 & 97.00 & 100.00 & 100.00
& 97.00 & 100.00 & 100.00 & 99.00 & 100.00 & 96.00
& 97.90 \\
\bottomrule
\end{tabular}%
}
\end{table}

\begin{table}[htbp]
\centering
\small
\tcaption{Preference agreement with expressiveness-oriented
pseudo-labels across emotion categories, in percent.
Each category contains 100 pairs, with pseudo-labels favoring the strong-emotion rendition. Dashes indicate unreported category-level rates.}
\label{tab:strongemotion}

\begin{tabular}{@{}lcccc@{}}
\toprule
Reward model & Happy & Angry & Sad & Overall \\
\midrule
Naturalness    & 6.00   & 0.00   & 0.00   & 2.00 \\
Expressiveness & 100.00 & 99.00 & 95.00 & 98.00 \\
\bottomrule
\end{tabular}
\end{table}

\paragraph{Preferences across emotional intensities.}
Table~\ref{tab:happyintensity} reveals contrasting preferences
between the two reward models.
The expressiveness reward model agrees with the higher-intensity
pseudo-labels in 97.90\% of pairs overall, with agreement rates
ranging from 90.00\% to 100.00\% across the ten comparisons.
The naturalness reward model, in contrast, agrees in only
14.80\% of pairs, with rates below 50\% in every comparison.
When ordinary speech is compared with increasing happiness
intensities, the naturalness model's preference for the emotional
version decreases from 35.00\% at intensity 0.4 to 6.00\%
at intensity 1.0.
Over the same comparisons, the expressiveness model's preference
increases from 90.00\% to 100.00\%.
The pattern persists when both versions use explicit emotion settings. At intensities 0.4 versus 1.0, the higher-intensity preference rates are 3.00\% for naturalness
and 100.00\% for expressiveness.
Thus, the difference is not limited to comparisons between
ordinary and emotional speech.

\paragraph{Preferences across emotion categories.}
Table~\ref{tab:strongemotion} summarizes the comparison across happiness, anger, and sadness.
Across the three emotions, the expressiveness model selects the strong-emotion rendition in 294 of 300 pairs (98.00\%), the same aggregate reported in Table~\ref{tab:probes}.
The naturalness reward model selects it in only 6.00\% of
happy pairs and none of the angry or sad pairs, yielding
an overall agreement rate of 2.00\%.
Thus the two rewards assign opposite preferences to most of the strong-versus-ordinary comparisons overall.

\paragraph{Interpretation and implications.}
The two rewards assign different rankings to the same controlled changes in emotional intensity. This is consistent with their annotation targets. A listener can find a rendition emotionally salient while judging its delivery exaggerated for the text. The probe measures how often each model chooses the more intense rendition. Listener judgments of appropriateness and measurements of the acoustic cues responsible for those choices would require separate experiments.

\subsection{Evaluation Against Audio Language Judges on an External Test Set}
\label{sec:judges}

We compare the VoiceJudge naturalness model with audio language judges on 158 external pairs drawn from MOSS-TTS v1.5 \citep{openmoss2026tts} and IndexTTS2 \citep{zhou2025indextts2}. The set contains 76 cross-system pairs and 82 within-system pairs. For each pair, the two raters agreed on which rendition sounded more natural.

\paragraph{Evaluation protocol.}
Generic audio language judges use a shared naturalness
instruction emphasizing electronic artifacts, mechanical
speech, distortion, and rigid flow.
They return scores, an A/B/tie decision, and a rationale.
SpeechJudge-GRM \citep{zhang2025speechjudge} uses its own prompt and has access to the target text. It generates a rationale and scores on a 1--10 scale.
Its task definition and information access therefore differ
from those of the generic judges.

The commercial judges are \href{https://ai.google.dev/gemini-api/docs/models/gemini-3.1-pro-preview}{Gemini 3.1 Pro Preview} \citep{google2026gemini} and Alibaba Cloud's \href{https://www.alibabacloud.com/help/en/model-studio/qwen-omni}{Qwen3.8-Omni-Flash and Qwen3.5-Omni-Flash} services \citep{alibaba2026omni}. The reported temperature is zero for all three. The open-weight generic judges are MOSS-Audio-8B-Thinking \citep{yang2026mossaudio}, Qwen3-Omni-30B-A3B-Instruct \citep{xu2025qwenomni}, and FireRedAudio \citep{shen2026firered}. We use their recorded deterministic decoding settings.
SpeechJudge-GRM uses a single sampled generation per pair,
with seed 20261103.

Table~\ref{tab:externaljudge} gives strict accuracy and the number of ties for each judge. A tie counts as an error against a directional human label.

\begin{table}[htbp]
\centering
\small
\tcaption{Evaluation against audio language judges on the
external naturalness test set of 76 cross-system and 82 within-system pairs.
Accuracy entries are percentages.}

\label{tab:externaljudge}

\begin{tabularx}{\linewidth}{@{}Xcccccc@{}}
\toprule
Judge & Correct & Overall & Inter & Intra & Macro & Tie \\
\midrule
VoiceJudge (naturalness)
& 94 & \textbf{59.49} & 59.21 & \textbf{59.76}
& \textbf{59.48} & 0 \\
SpeechJudge-GRM
& 91 & 57.59 & \textbf{60.53} & 54.88 & 57.70 & 0 \\
Gemini 3.1 Pro Preview
& 89 & 56.33 & 59.21 & 53.66 & 56.43 & 0 \\
MOSS-Audio-8B-Thinking
& 87 & 55.06 & 59.21 & 51.22 & 55.22 & 7 \\
Qwen3.8-Omni-Flash
& 80 & 50.63 & 57.89 & 43.90 & 50.90 & 27 \\
Qwen3.5-Omni-Flash
& 29 & 18.35 & 28.95 & 8.54 & 18.74 & 114 \\
Qwen3-Omni-30B-A3B-Instruct
& 22 & 13.92 & 18.42 & 9.76 & 14.09 & 121 \\
FireRedAudio
& 7 & 4.43 & 7.89 & 1.22 & 4.56 & 150 \\
\bottomrule
\end{tabularx}
\end{table}

\paragraph{Results and analysis.}
As shown in Table~\ref{tab:externaljudge}, VoiceJudge achieves
the highest observed overall accuracy among the evaluated
configurations, correctly predicting 94 of 158 preferences
(59.49\%).
SpeechJudge-GRM follows with 91 correct predictions
(57.59\%), while Gemini 3.1 Pro Preview and
MOSS-Audio-8B-Thinking achieve 56.33\% and 55.06\%,
respectively.

VoiceJudge also exhibits balanced performance across pair
types, with 59.21\% inter-system accuracy and 59.76\%
intra-system accuracy.
SpeechJudge-GRM performs slightly better on inter-system
pairs, at 60.53\%, but achieves lower intra-system accuracy,
at 54.88\%.
VoiceJudge's higher overall accuracy is therefore driven
by its stronger performance on intra-system comparisons.
Its macro accuracy of 59.48\% is also the highest among
the configurations in this comparison. Several generic judges frequently return ties,
which substantially reduces their strict accuracy.
Qwen3-Omni-30B-A3B-Instruct, Qwen3.5-Omni-Flash, and
FireRedAudio produce 121, 114, and 150 ties, respectively,
out of 158 comparisons.

VoiceJudge makes ten more correct decisions than the majority-direction baseline (84/158) and three more than SpeechJudge-GRM. The small external set and the differences in inputs and decoding limit how broadly we can interpret these margins.

\subsection{Evaluation of Input-Order and Target-Text Effects}

We examine how audio presentation order and the availability of target text affect pairwise judgments.
Both evaluations use the same external set of 158 pairs.
For the input-order evaluation, we compare predictions under
the original order (AB) and the reversed order (BA).
For the target-text evaluation, we compare SpeechJudge-GRM
with and without target text while keeping the AB order fixed.
In both evaluations the VoiceJudge naturalness model scores each waveform independently and deterministically.

\paragraph{Input-order consistency.}
We measure order consistency by checking whether a model
selects the same underlying audio sample after the input
positions are swapped.
Position-based predictions are therefore mapped back to
audio identities before consistency is calculated.

As shown in Table~\ref{tab:order}, VoiceJudge selects the same
audio in all 158 pairs, achieving 100.00\% consistency and
59.49\% accuracy under both orders.
This invariance is consistent with its independent
deterministic scoring of each audio sample.
SpeechJudge-GRM, in contrast, selects the same audio in
72 of 158 pairs, yielding 45.57\% consistency.
Its consistency is 53.95\% for inter-system pairs and
37.80\% for intra-system pairs.
Although its aggregate accuracy changes only from 57.59\%
under AB to 55.06\% under BA, its selected audio changes
in 86 pairs.
Among these changes, 45 turn a correct prediction into
an incorrect one, while 41 turn an incorrect prediction
into a correct one.
Thus, similar aggregate accuracy across orders can conceal
substantial instability at the pair level.

\begin{table}[htbp]
\centering
\small
\tcaption{Input-order evaluation on the external set.
Consistency is the percentage of pairs for which the same
audio identity is selected under AB and BA.
Accuracy and consistency are reported in percent.}
\label{tab:order}

\begin{tabularx}{\linewidth}{@{}Xcccc@{}}
\toprule
Model &
\shortstack{AB\\accuracy} &
\shortstack{BA\\accuracy} &
\shortstack{Same audio\\pairs} &
Consistency \\
\midrule
VoiceJudge
& 59.49 & 59.49 & 158/158 & 100.00 \\
SpeechJudge-GRM
& 57.59 & 55.06 & 72/158 & 45.57 \\
\bottomrule
\end{tabularx}
\end{table}

\paragraph{Position preference.}
To further characterize the order-dependent predictions,
we examine how often each model selects the second input
position, denoted by B.
SpeechJudge-GRM selects B in 117 of 158 judgments under AB
and 111 of 158 judgments under BA.
Across both orders, it therefore selects the second position
in 228 of 316 judgments (72.15\%), even though the reference
positions are exactly balanced by the swap.
It selects B under both orders for 78 pairs and A under
both orders for eight pairs.
These 86 pairs account for all cases in which its selected
audio identity changes.

VoiceJudge selects B in 60 pairs under AB and 98 pairs
under BA.
It never selects the same position under both orders,
because it consistently follows the same audio identity.
These results demonstrate order-invariant behavior for
VoiceJudge and a pronounced second-position preference
for the evaluated SpeechJudge-GRM configuration.

\paragraph{Effect of target text.}
We next remove target text from SpeechJudge-GRM while keeping
the AB order fixed.
As shown in Table~\ref{tab:textablation}, its accuracy
decreases from 57.59\% (91/158) with text to 53.16\% (84/158)
without text, a reduction of 4.43 percentage points.
Both inter-system and intra-system accuracy decrease,
from 60.53\% to 55.26\% and from 54.88\% to 51.22\%,
respectively.
VoiceJudge, which uses audio only, achieves 59.49\% accuracy,
exceeding both SpeechJudge-GRM configurations in this
evaluation.

\begin{table}[htbp]
\centering
\small
\tcaption{Target-text evaluation on the external set under
fixed AB order. Accuracy entries are percentages.
Only SpeechJudge-GRM receives target text in this ablation. VoiceJudge scores the audio alone.}
\label{tab:textablation}

\begin{tabularx}{\linewidth}{@{}Xccccc@{}}
\toprule
Model / input & Correct & Overall & Inter & Intra & Macro \\
\midrule
VoiceJudge, audio only
& 94/158 & 59.49 & 59.21 & 59.76 & 59.48 \\
SpeechJudge-GRM, with text
& 91/158 & 57.59 & 60.53 & 54.88 & 57.70 \\
SpeechJudge-GRM, no text
& 84/158 & 53.16 & 55.26 & 51.22 & 53.24 \\
\bottomrule
\end{tabularx}
\end{table}

Removing target text also coincides with a stronger
second-position preference.
SpeechJudge-GRM's B-selection rate increases from 74.05\%
(117/158) with text to 91.14\% (144/158) without text.
Of the 35 predictions that change, 31 switch from A to B
and only four switch from B to A.
These changes include 21 correct-to-incorrect transitions
and 14 incorrect-to-correct transitions, accounting for
the net loss of seven correct predictions.

The reference labels contain 84 A preferences and
74 B preferences.
Without text, SpeechJudge-GRM correctly predicts only
12 of the 84 A-labeled pairs, compared with 72 of the
74 B-labeled pairs.
Its overall accuracy therefore conceals strongly asymmetric
performance across reference positions.
Although the no-text accuracy of 53.16\% numerically equals
the majority-label reference, the majority baseline always selects A and the no-text model selects B on most pairs.

For SpeechJudge-GRM, removing the text changes both accuracy and the frequency with which the judge selects the second input. Reporting both measures helps distinguish a change in agreement with listeners from a change in position preference.
Whether this pattern persists under other prompts or decoding settings remains open.

\section{Reward-Guided TTS Post-Training}

\label{sec:adaptation}

We use the VoiceJudge naturalness reward in two settings. For offline post-training, each base model synthesizes several renditions of the same text with the same reference voice. Rejection-sampling fine-tuning (RSFT) \citep{dong2023raft} trains on the highest-ranked rendition. Direct preference optimization (DPO) \citep{rafailov2023dpo} uses the highest- and lowest-ranked renditions as a preference pair. We evaluate these runs using character error rate (CER) and speaker similarity (SIM). In a separate experiment, we use VoiceJudge as the online reward for group relative policy optimization (GRPO) on Qwen3-TTS and evaluate naturalness by paired listening. Each run starts from its original base model.

\subsection{Direct Preference Optimization}

\paragraph{Qwen3-TTS.}
We generate six candidates for each of 5,000 training texts with
Qwen3-TTS-12Hz-1.7B-Base \citep{hu2026qwen3tts}. Ranking with the VoiceJudge
naturalness reward yields 5,000 preference pairs. We compute the sequence
score across all 16 codebooks and train with $\beta=0.6$, a learning rate of
$10^{-6}$, a global batch size of 64. 

\paragraph{Llasa-1B.}
We generate six candidates for each of 5,000 text and reference-speech
conditions using the Llasa-1B base model \citep{ye2025llasa}, with temperature 0.8 and top-$p$
0.95. After deduplicating candidates with valid scores within each
condition, we select the highest- and lowest-scoring candidates to obtain
4,943 preference pairs. 
We update the full language model, freeze the base reference and XCodec2,
and optimize the DPO loss alone. Training uses $\beta=0.1$, AdamW, a fixed
learning rate of $10^{-6}$, and a global batch size of 64. 

\paragraph{VoxCPM2.}
We generate six candidates for each of 5,000 text and reference-speech
conditions with the VoxCPM2 base model \citep{zhou2026voxcpm2}, using ten
flow sampling steps and a classifier-free guidance (CFG) scale of 2.0 \citep{ho2022cfg}. We rank
these candidates by the VoiceJudge naturalness reward and form 5,000
preference pairs. Under teacher forcing, we compute the mean squared flow-matching
loss $\ell_{\mathrm{FM},\theta}$ \citep{lipman2023flow} on the saved continuous latents and use
its negative, $s_\theta=-\ell_{\mathrm{FM},\theta}$, as a surrogate
sequence score. The flow-based DPO objective is
\begin{equation}
\begin{aligned}
\mathcal{L}_{\mathrm{Flow\text{-}DPO}}
= \mathbb{E}\Big[
&-\log\sigma\!\left(
  \beta\left[
  (s_\theta^+ - s_{\rm ref}^+) - (s_\theta^- - s_{\rm ref}^-)
  \right]\right) \\
&+ 0.1\,\ell_{\mathrm{FM},\theta}^{+}
\Big],
\end{aligned}
\end{equation}
where $+$ and $-$ denote the chosen and rejected candidates. We share the
sampled time and noise across both candidates and both models. The
reference model, AudioVAE, and stop prediction head are frozen. We use
AdamW, a fixed learning rate of $10^{-6}$, and a global
batch size of 64.

\subsection{Rejection-Sampling Fine-Tuning}

\paragraph{Qwen3-TTS.}
For each of 5,000 training texts, we select the candidate with the
highest VoiceJudge naturalness score among six samples from
Qwen3-TTS-12Hz-1.7B-Base. We train on the saved 16-codebook representations
of the 5,000 selected utterances. We use a learning rate of $10^{-6}$, a global batch
size of 64.

\paragraph{VoxCPM2.}
For each of 5,000 training texts, we generate ten candidates and select
the one with the highest VoiceJudge naturalness score. We train on the
saved latents of the 5,000 selected utterances using the flow-matching
loss, with AudioVAE and the stop prediction head frozen. Training uses CFG with a conditioning dropout
probability of 0.1. We use a learning rate of $10^{-6}$, a global batch
size of 64. Inference
uses ten flow sampling steps and CFG of 2.0.

\subsection{Group Relative Policy Optimization}

\paragraph{Qwen3-TTS.}
We initialize the GRPO policy from Qwen3-TTS-12Hz-1.7B-Base and keep a frozen copy as the reference policy. We draw training batches from 99,979 Chinese prompts constructed from Emilia. Each prompt pairs a reference utterance and its transcript with target text from a different utterance. At each step, we sample eight candidates for each of 64 prompts at temperature 1.0 with top-$k$ 50. We retain candidates that emit an end-of-sequence token within 512 frames and use groups with at least two valid candidates. VoiceJudge scores each candidate for naturalness. Within each group, score differences of at most 0.1 in absolute value count as ties. Larger differences yield signed votes that increase linearly in magnitude up to a full vote at 0.8. We average each candidate's votes and standardize the rewards within the group to obtain utterance-level advantages. We train for 500 steps with AdamW, a learning rate of $10^{-6}$, weight decay of $5\times10^{-5}$, a policy clipping threshold of 0.2, and a KL coefficient of 0.01. We use the step-200 checkpoint for the A/B listening test.

\subsection{Off-policy Post-Training Results}

We evaluate each model on a main test set of 1,000 samples, an
external test set of 200 samples, and their combined set.
Following Seed-TTS-Eval, we use character error rate (CER, \%)
and speaker similarity (SIM) as evaluation metrics.

\begin{table*}[htbp]
\centering\small
\tcaption{Performance of TTS models after VoiceJudge-guided offline post-training.}
\label{tab:adapt}
\begin{tabular}{@{}llcccccc@{}}
\toprule
\multirow{2}{*}{Model} &
\multirow{2}{*}{Configuration} &
\multicolumn{2}{c}{Main} &
\multicolumn{2}{c}{External} &
\multicolumn{2}{c}{Combined} \\
\cmidrule(lr){3-4}
\cmidrule(lr){5-6}
\cmidrule(lr){7-8}
& & CER (\%) $\downarrow$ & SIM $\uparrow$
  & CER (\%) $\downarrow$ & SIM $\uparrow$
  & CER (\%) $\downarrow$ & SIM $\uparrow$ \\
\midrule
\multirow{2}{*}{Llasa-1B}
& Base     & 8.56 & 0.71 & 2.39 & 0.77 & 7.54 & 0.72 \\
& DPO      & 1.52 & 0.73 & 0.64 & 0.77 & 1.37 & 0.74 \\
\midrule
\multirow{3}{*}{Qwen3-TTS}
& Base     & 0.89 & 0.79 & 0.64 & 0.86 & 0.85 & 0.80 \\
& DPO      & 0.87 & 0.79 & 0.63 & 0.85 & 0.83 & 0.80 \\
& RSFT     & 0.91 & 0.79 & 0.65 & 0.86 & 0.86 & 0.80 \\
\midrule
\multirow{3}{*}{VoxCPM2}
& Base     & 1.00 & 0.82 & 0.73 & 0.86 & 0.95 & 0.82 \\
& Flow-DPO & 0.99 & 0.81 & 0.70 & 0.85 & 0.94 & 0.82 \\
& RSFT     & 0.98 & 0.80 & 0.71 & 0.85 & 0.93 & 0.81 \\
\bottomrule
\end{tabular}
\end{table*}

The effect of VoiceJudge-guided offline post-training depends on the starting model. As shown in Table~\ref{tab:adapt}, Llasa-1B achieves the largest joint improvement. On the combined test set, DPO reduces CER from 7.54\% to 1.37\% and increases SIM from 0.72 to 0.74.

In contrast, Qwen3-TTS and VoxCPM2 already achieve baseline CERs below 1\%. For Qwen3-TTS, DPO reduces CER from 0.85\% to 0.83\% with a marginal decrease in SIM, whereas RSFT slightly improves SIM at the cost of a higher CER. For VoxCPM2, both Flow-DPO and RSFT reduce CER slightly while decreasing SIM.

Although the improvements in CER and SIM are marginal for Qwen3-TTS and VoxCPM2, listening suggests improvements in speech naturalness that are not adequately reflected by these metrics. This observation motivates us to explore an online reinforcement learning approach based on GRPO, directly optimizing speech naturalness using VoiceJudge as the reward model. We further conduct systematic human listening evaluations to assess the effectiveness of the naturalness reward model in improving perceived speech naturalness.

\subsection{On-policy Post-Training Results}
\label{sec:grpo}

\paragraph{Training and listening protocol.}

From the first to the final 500-step interval, the mean VoiceJudge naturalness score increased from 1.711 to 1.851, while the within-prompt standard deviation decreased from 0.382 to 0.353. Both measures fluctuated during training. Over the same intervals, the codebook-weighted KL loss increased steadily from 0.564 to 0.801, indicating growing divergence from the frozen reference policy.

We compare the step-200 checkpoint with the base model on 150 Chinese prompts, 50 each from \emph{Seed hard} \citep{anastassiou2024seed}, \emph{prosody}, and \emph{expressive}. Ten listeners compared paired renditions labeled A and B. For each pair, they chose the more natural rendition or recorded a tie. For each listener, we divide GRPO wins by non-tied comparisons, then average these rates with equal weight per listener.

\begin{table}[htbp]
\centering\small
\tcaption{Qwen3-TTS naturalness judgments after VoiceJudge-guided GRPO. The three outcome columns give observed vote totals. The final column gives the mean of the ten listeners' win rates.}

\label{tab:grpo-listening}
\begin{tabular}{@{}lrrrrr@{}}
\toprule
Test set & Prompts & GRPO wins & Base wins & Ties & Mean GRPO win rate \\
\midrule
Seed hard  & 50  & 274 & 167 & 59 & 62.1\% \\
prosody    & 50  & 275 & 203 & 22 & 57.5\% \\
expressive & 50  & 283 & 204 & 13 & 58.1\% \\
\midrule
Overall    & 150 & 832 & 574 & 94 & 59.2\% \\
\bottomrule
\end{tabular}
\end{table}

\begin{figure}[htbp]
\centering
\includegraphics[width=0.96\linewidth]{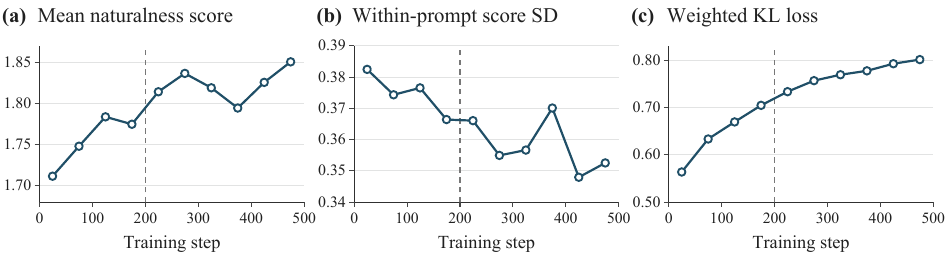}
\caption{Training dynamics of VoiceJudge-guided GRPO on Qwen3-TTS. Panels show (a) the mean VoiceJudge naturalness score, (b) the within-prompt standard deviation of candidate scores, and (c) the codebook-weighted KL loss. Each point represents a non-overlapping interval of 50 training steps. Dashed lines mark the step-200 checkpoint used for human evaluation.}
\label{fig:grpo_training_paper}
\end{figure}

\begin{figure}[htbp]
\centering
\includegraphics[width=0.96\linewidth]{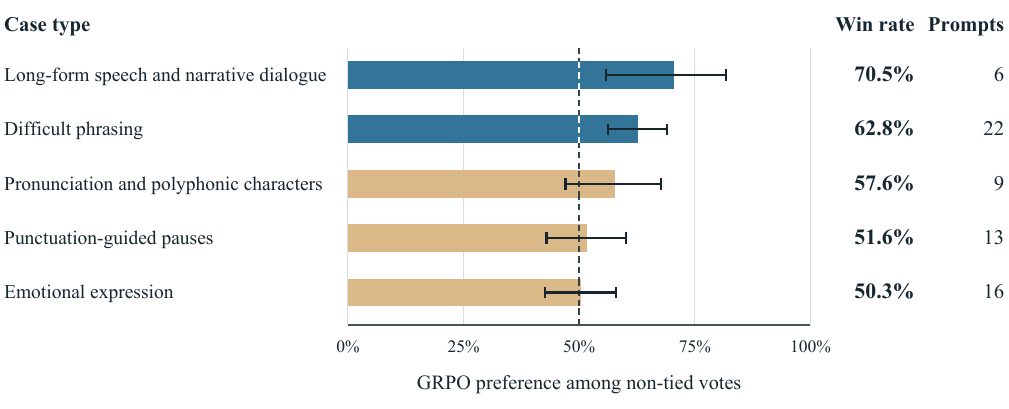}
\caption{Case types with a GRPO win rate above 50\%. Points give the share of pooled non-tied votes for GRPO. Whiskers show descriptive vote-level 95\% Wilson intervals. Table~\ref{tab:grpo-listening} covers all 50.}
\label{fig:grpo-cases}
\end{figure}

\paragraph{Naturalness preferences.}
The mean listener win rate for GRPO was 59.2\% overall (Table~\ref{tab:grpo-listening}). The exploratory breakdown in Figure~\ref{fig:grpo-cases} reveals varying degrees of improvement across speech scenarios. The strongest preference was observed in long-form speech and narrative dialogue (31 of 44 non-tied votes across six prompts), followed by difficult phrasing (135 of 215 votes across 22 prompts). This pattern is consistent with the primary focus of our naturalness reward model on pause placement and prosodic organization, which are particularly important for maintaining fluent and coherent delivery in long utterances and linguistically challenging contexts. Punctuation-guided pauses showed limited improvement, potentially because the base model already handles explicit punctuation cues reasonably well. Emotional expression was also close to parity, as emotional expressiveness is not an explicit optimization target of our reward model. 

Overall, these results demonstrate the effectiveness of VoiceJudge as a naturalness reward model for online reinforcement learning. The gains are particularly evident in long-form speech, narrative dialogue, and challenging linguistic contexts, suggesting that VoiceJudge provides meaningful optimization signals for perceptual naturalness beyond what conventional CER and SIM metrics can capture.

\FloatBarrier

\section{Limitations and Future Work}
\paragraph{Information mismatch and dimension scope.}
Annotators can use text and prosodic markers, while the current reward consumes only audio. Tasks such as intended emphasis and ambiguity resolution may require information unavailable at inference. Context-conditioned models and carefully separated acoustic-versus-semantic evaluations are a natural next step. 

\paragraph{Coverage across reward dimensions.}
Naturalness and expressiveness receive the most detailed evaluation. The four specialized dimensions have only 126--268 internal test pairs each. Within-system accuracy is below 50\% for emphasis, syllable elision, and syllable weakening. Code-switching naturalness shows higher accuracy, but its test set contains just 204 pairs. More examples of subtle within-system differences, broader phonetic coverage, and additional independent judgments would make these comparisons more informative.

\paragraph{Language and context.}
VoiceJudge is trained on Chinese speech, including Chinese--English code switching. Generalization to other languages and accents remains open. Extending the evaluation to English will require language-specific guidance on pronunciation and prosody. 

\paragraph{Benchmark development.}
We plan to expand coverage of synthesis systems and natural recordings, document annotation protocols, and release versioned judge checkpoints and reproducible scoring procedures. Both utterance-level agreement and system-level rankings should be evaluated against independent listener judgments. Comparisons between self-supervised encoders and audio language models should match their inputs and inference budgets where possible. We also plan to measure inference latency, memory use, and behavior on long utterances.

\section{Conclusion}
VoiceJudge learns separate rewards for nine perceptual dimensions of Chinese synthesized speech. On all nine internal tests, the models predict listener preferences more accurately across synthesis systems than within a single system. The distinction matters even for naturalness, the most extensively evaluated dimension. Its 67.35\% overall accuracy falls to 55.80\% on within-system pairs, close to the 54.90\% majority-direction baseline for those pairs. On the external set, the naturalness model agrees with listeners on 94 of 158 comparisons and preserves its choice on all 158 input-order reversals. The controlled emotion comparisons also show why the choice of reward matters. Across 1,000 comparisons of happiness intensity, the expressiveness model usually selects the stronger rendition and the naturalness model usually selects the milder one.

Using VoiceJudge to select offline training data improved both CER and SIM for Llasa-1B on the combined test set. The changes were smaller and involved trade-offs on Qwen3-TTS and VoxCPM2. In the Qwen3-TTS listening test, the mean preference for the GRPO checkpoint was 59.2\%. Listeners more often chose GRPO for difficult phrasing and long-form dialogue in an exploratory analysis.

\section{Ethics and Resource Availability}
Speech recordings and reference voices can contain identifying information. Dataset release and downstream use should follow source licenses, permissions, and applicable privacy requirements. The models should not be used to infer speaker identity, personal traits, or the validity of a person's accent. Preference models can encode recording, voice, dialect, and style biases, so low scores should not be interpreted as judgments about speakers.

\section*{Acknowledgments}

We thank Bengu Wu, Guirong Chang, Yingying Sun, and the
annotation team at Yutu Zhineng for their efforts in
organizing and conducting the annotations.
\clearpage
\bibliographystyle{colm2024_conference}
\bibliography{references}

@inproceedings{saeki2022utmos,
 title={{UTMOS}: UTokyo-SaruLab System for VoiceMOS Challenge 2022},
 author={Saeki, Takaaki and Xin, Detai and Nakata, Wataru and Koriyama, Tomoki and Takamichi, Shinnosuke and Saruwatari, Hiroshi},
 booktitle={Interspeech 2022}, year={2022}, url={https://www.isca-archive.org/interspeech_2022/saeki22c_interspeech.html}, pages={4521--4525}, doi={10.21437/Interspeech.2022-439}}

@inproceedings{manku2025emergent,
 title={{EmergentTTS-Eval}: Evaluating TTS Models on Complex Prosodic, Expressiveness, and Linguistic Challenges Using Model-as-a-Judge},
 author={Manku, Ruskin Raj and Tang, Yuzhi and Shi, Xingjian and Li, Mu and Smola, Alexander J.},
 booktitle={Advances in Neural Information Processing Systems}, year={2025}, url={https://proceedings.nips.cc/paper_files/paper/2025/hash/04970a25af46918606ba2cf0a3d7905d-Abstract-Datasets_and_Benchmarks_Track.html}, pages={3514--3564}, doi={10.52202/085713-0110}}

@article{huang2025instruct,
 title={{InstructTTSEval}: Benchmarking Complex Natural-Language Instruction Following in Text-to-Speech Systems},
 author={Huang, Kexin and Tu, Qian and Fan, Liwei and Yang, Chenchen and Zhang, Dong and Li, Shimin and Fei, Zhaoye and Cheng, Qinyuan and Qiu, Xipeng},
 journal={arXiv preprint arXiv:2506.16381}, year={2025}, url={https://arxiv.org/abs/2506.16381}}

@article{wang2026prism,
 title={{TTS-PRISM}: A Perceptual Reasoning and Interpretable Speech Model for Fine-Grained Diagnosis},
 author={Wang, Xi and Wang, Jie and Song, Xingchen and Song, Baijun and Xie, Jingran and Shao, Jiahe and Lin, Zijian and Wu, Di and Meng, Meng and Luan, Jian and Wu, Zhiyong},
 journal={arXiv preprint arXiv:2604.22225}, year={2026}, url={https://arxiv.org/abs/2604.22225}}

@inproceedings{zhang2025intp,
 title={Advancing Zero-shot Text-to-Speech Intelligibility across Diverse Domains via Preference Alignment},
 author={Zhang, Xueyao and Wang, Yuancheng and Wang, Chaoren and Li, Ziniu and Chen, Zhuo and Wu, Zhizheng},
 booktitle={Proceedings of the 63rd Annual Meeting of the Association for Computational Linguistics (Volume 1: Long Papers)},
 pages={12251--12270}, year={2025}, doi={10.18653/v1/2025.acl-long.598}, url={https://aclanthology.org/2025.acl-long.598/}}

@inproceedings{zhang2025speechjudge,
 title={{SpeechJudge}: Towards Human-Level Judgment for Speech Naturalness},
 author={Zhang, Xueyao and Wang, Chaoren and Liao, Huan and Li, Ziniu and Wang, Yuancheng and Wang, Li and Jia, Dongya and Chen, Yuanzhe and Li, Xiulin and Chen, Zhuo and Wu, Zhizheng},
 booktitle={International Conference on Learning Representations}, year={2026}, url={https://proceedings.iclr.cc/paper_files/paper/2026/hash/8acd02d0c55edc3b47a7f9aa42b9cfae-Abstract-Conference.html}}

@article{hsu2021hubert,
 title={{HuBERT}: Self-Supervised Speech Representation Learning by Masked Prediction of Hidden Units},
 author={Hsu, Wei-Ning and Bolte, Benjamin and Tsai, Yao-Hung Hubert and Lakhotia, Kushal and Salakhutdinov, Ruslan and Mohamed, Abdelrahman},
 journal={IEEE/ACM Transactions on Audio, Speech, and Language Processing}, volume={29}, pages={3451--3460}, doi={10.1109/TASLP.2021.3122291}, year={2021}, url={https://doi.org/10.1109/TASLP.2021.3122291}}

@inproceedings{rafailov2023dpo,
 title={Direct Preference Optimization: Your Language Model is Secretly a Reward Model},
 author={Rafailov, Rafael and Sharma, Archit and Mitchell, Eric and Manning, Christopher D. and Ermon, Stefano and Finn, Chelsea},
 booktitle={Advances in Neural Information Processing Systems}, year={2023}, url={https://dblp.org/rec/conf/nips/RafailovSMMEF23}}

@inproceedings{he2024emilia,
 title={{Emilia}: An Extensive, Multilingual, and Diverse Speech Dataset for Large-Scale Speech Generation},
 author={He, Haorui and Shang, Zengqiang and Wang, Chaoren and Li, Xuyuan and Gu, Yicheng and Hua, Hua and Liu, Liwei and Yang, Chen and Li, Jiaqi and Shi, Peiyang and Wang, Yuancheng and Chen, Kai and Zhang, Pengyuan and Wu, Zhizheng},
 booktitle={IEEE Spoken Language Technology Workshop (SLT)}, year={2024}, url={https://doi.org/10.1109/SLT61566.2024.10832365}, pages={885--890}, doi={10.1109/SLT61566.2024.10832365}}

@article{audiobox,
  author       = {Andros Tjandra and
                  Yi{-}Chiao Wu and
                  Baishan Guo and
                  John Hoffman and
                  Brian Ellis and
                  Apoorv Vyas and
                  Bowen Shi and
                  Sanyuan Chen and
                  Matt Le and
                  Nick Zacharov and
                  Carleigh Wood and
                  Ann Lee and
                  Wei{-}Ning Hsu},
  title        = {Meta Audiobox Aesthetics: Unified Automatic Quality Assessment for
                  Speech, Music, and Sound},
  journal      = {CoRR},
  volume       = {abs/2502.05139},
  year         = {2025},
  url          = {https://doi.org/10.48550/arXiv.2502.05139},
  doi          = {10.48550/ARXIV.2502.05139},
  eprinttype   = {arXiv},
  eprint       = {2502.05139},
  bibsource    = {dblp computer science bibliography, https://dblp.org}
}

@article{bradley1952paired,
 title={Rank Analysis of Incomplete Block Designs: I. The Method of Paired Comparisons},
 author={Bradley, Ralph Allan and Terry, Milton E.},
 journal={Biometrika}, volume={39}, number={3--4}, pages={324--345}, year={1952},
 doi={10.1093/biomet/39.3-4.324}, url={https://doi.org/10.1093/biomet/39.3-4.324}}

@inproceedings{zhou2025indextts2,
 title={{IndexTTS2}: A Breakthrough in Emotionally Expressive and Duration-Controlled Auto-Regressive Zero-Shot Text-to-Speech},
 author={Zhou, Siyi and Zhou, Yiquan and He, Yi and Zhou, Xun and Wang, Jinchao and Deng, Wei and Shu, Jingchen},
 booktitle={Proceedings of the AAAI Conference on Artificial Intelligence}, year={2026}, url={https://doi.org/10.1609/AAAI.V40I41.40820}, pages={35139--35148}, doi={10.1609/AAAI.V40I41.40820}}

@article{hu2026qwen3tts,
 title={{Qwen3-TTS} Technical Report},
 author={Hu, Hangrui and Zhu, Xinfa and He, Ting and Guo, Dake and Zhang, Bin and Wang, Xiong and Guo, Zhifang and Jiang, Ziyue and Hao, Hongkun and Guo, Zishan and Zhang, Xinyu and Zhang, Pei and Yang, Baosong and Xu, Jin and Zhou, Jingren and Lin, Junyang},
 journal={arXiv preprint arXiv:2601.15621}, year={2026}, url={https://arxiv.org/abs/2601.15621}}

@article{zhou2026voxcpm2,
 title={{VoxCPM2} Technical Report},
 author={Zhou, Yixuan and Zeng, Guoyang and Liu, Xin and Li, Xiang and Yu, Renjie and Gui, Jiancheng and Wu, Jiaheng and Wang, Ziyang and Shen, Xudong and Ye, Runchuan and Zhang, Zhisheng and Zhou, Jiuyang and Bai, Bingsong and Sun, Weiyue and Deng, Mengyuan and Shi, Qundong and Wu, Zhiyong and Liu, Zhiyuan},
 journal={arXiv preprint arXiv:2606.06928}, year={2026}, url={https://arxiv.org/abs/2606.06928}}

@inproceedings{zhu2026omnivoice,
  author = {Han Zhu and Lingxuan Ye and Wei Kang and Zengwei Yao and Liyong Guo and Fangjun Kuang and Zhifeng Han and Weiji Zhuang and Long Lin and Daniel Povey},
  title = {{OmniVoice: Towards Omnilingual Zero-Shot Text-to-Speech with Diffusion Language Models}},
  booktitle={Interspeech 2026},
  year={2026},
  url={https://www.isca-archive.org/interspeech_2026/zhu26e_interspeech.html}, pages={266--271}, doi={10.21437/Interspeech.2026-3256}
}

@article{li2026pilottts,
  author = {Bowen Li and Shaotong Guo and Zhen Wang and Yang Xiang and Mingli Jin and Yihang Lin and Jiahui Zhao and Weibo Xiong and Dongrui Zhang and Keming Chen and Yunze Gao and Zeyang Lin and Yuze Zhou and Yue Liu},
  title = {{PilotTTS: A Disciplined Modular Recipe for Competitive Speech Synthesis}},
  journal = {arXiv preprint arXiv:2605.27258},
  year = {2026},
  url = {https://arxiv.org/abs/2605.27258}
}

@article{xu2026xvoice,
  author = {Rixi Xu and Qingyu Liu and Haitao Li and Yushen Chen and Zhikang Niu and Yunting Yang and Jian Zhao and Ke Li and Berrak Sisman and Qinyuan Cheng and Xipeng Qiu and Kai Yu and Xie Chen},
  title = {{X-Voice: Enabling Everyone to Speak 30 Languages via Zero-Shot Cross-Lingual Voice Cloning}},
  journal = {arXiv preprint arXiv:2605.05611},
  year = {2026},
  url = {https://arxiv.org/abs/2605.05611}
}

@article{shi2026qwenasr,
  author = {Xian Shi and Xiong Wang and Zhifang Guo and Yongqi Wang and Pei Zhang and Xinyu Zhang and Zishan Guo and Hongkun Hao and Yu Xi and Baosong Yang and Jin Xu and Jingren Zhou and Junyang Lin},
  title = {{Qwen3-ASR Technical Report}},
  journal = {arXiv preprint arXiv:2601.21337},
  year = {2026},
  url = {https://arxiv.org/abs/2601.21337}
}

@article{ye2025llasa,
  author = {Zhen Ye and Xinfa Zhu and Chi-Min Chan and Xinsheng Wang and Xu Tan and Jiahe Lei and Yi Peng and Haohe Liu and Yizhu Jin and Zheqi Dai and Hongzhan Lin and Jianyi Chen and Xingjian Du and Liumeng Xue and Yunlin Chen and Zhifei Li and Lei Xie and Qiuqiang Kong and Yike Guo and Wei Xue},
  title = {{Llasa: Scaling Train-Time and Inference-Time Compute for Llama-based Speech Synthesis}},
  journal = {arXiv preprint arXiv:2502.04128},
  year = {2025},
  url = {https://arxiv.org/abs/2502.04128}
}

@article{shao2024grpo,
  author = {Zhihong Shao and Peiyi Wang and Qihao Zhu and Runxin Xu and Junxiao Song and Xiao Bi and Haowei Zhang and Mingchuan Zhang and Y.K. Li and Y. Wu and Daya Guo},
  title = {{DeepSeekMath: Pushing the Limits of Mathematical Reasoning in Open Language Models}},
  journal = {arXiv preprint arXiv:2402.03300},
  year = {2024},
  url = {https://arxiv.org/abs/2402.03300}
}

@article{dong2023raft,
  author = {Hanze Dong and Wei Xiong and Deepanshu Goyal and Yihan Zhang and Winnie Chow and Rui Pan and Shizhe Diao and Jipeng Zhang and Kashun Shum and Tong Zhang},
  title = {{RAFT: Reward rAnked FineTuning for Generative Foundation Model Alignment}},
  journal={Transactions on Machine Learning Research}, volume={2023},
  year = {2023},
  url={https://dblp.org/rec/journals/tmlr/Dong0GZCPDZS023}
}

@article{lian2026dotstts,
  author = {Shi Lian and Changtao Li and Bohan Li and Hankun Wang and Da Zheng and Junfeng Tian and Yufeng Ma and Colin Zhang and Kai Yu},
  title = {{dots.tts Technical Report}},
  journal = {arXiv preprint arXiv:2606.07080},
  year = {2026},
  url = {https://arxiv.org/abs/2606.07080}
}

@article{yang2026mossaudio,
  author = {Chen Yang and Chufan Yu and Hanfu Chen and Jie Zhu and Jingqi Chen and Ke Chen and Wenxuan Wang and Yang Wang and Yaozhou Jiang and Yi Jiang and Zhengyuan Lin and Ziqi Chen and Zhaoye Fei and Chenghao Liu and Donghua Yu and Jun Zhan and Kang Yu and Kexin Huang and Liwei Fan and Mingshu Chen and Qinyuan Cheng and Ruixiao Li and Shimin Li and Songlin Wang and Xingjian Zhao and Yang Gao and Yitian Gong and Yiyang Zhang and Zhe Xu and Xipeng Qiu},
  title = {{MOSS-Audio Technical Report}},
  journal = {arXiv preprint arXiv:2606.01802},
  year = {2026},
  url = {https://arxiv.org/abs/2606.01802}
}

@article{shen2026firered,
  author = {Feiyu Shen and Fenglong Xie and Junjie Li and Kun Xie and Lei Xie and Xu Tang and Xuelong Geng and Yan Jia and Yao Hu and Yichen Han and Yichen Wu and Ziqi Dai and Junjie Chen and Kai Huang and Manzhen Wei and Yixuan Li},
  title = {{FireRedAudio: A General-Purpose Audio Language Model with Decoupled Continuous Representations for Understanding and Generation}},
  journal = {arXiv preprint arXiv:2608.24168},
  year = {2026},
  url = {https://arxiv.org/abs/2608.24168}
}

@article{xu2025qwenomni,
  author = {Jin Xu and Zhifang Guo and Hangrui Hu and Yunfei Chu and Xiong Wang and Jinzheng He and Yuxuan Wang and Xian Shi and Ting He and Xinfa Zhu and Yuanjun Lv and Yongqi Wang and Dake Guo and He Wang and Linhan Ma and Pei Zhang and Xinyu Zhang and Hongkun Hao and Zishan Guo and Baosong Yang and Bin Zhang and Ziyang Ma and Xipin Wei and Shuai Bai and Keqin Chen and Xuejing Liu and Peng Wang and Mingkun Yang and Dayiheng Liu and Xingzhang Ren and Bo Zheng and Rui Men and Fan Zhou and Bowen Yu and Jianxin Yang and Le Yu and Jingren Zhou and Junyang Lin},
  title = {{Qwen3-Omni Technical Report}},
  journal = {arXiv preprint arXiv:2509.17765},
  year = {2025},
  url = {https://arxiv.org/abs/2509.17765}
}

@inproceedings{tian2024alignment,
  author = {Jinchuan Tian and Chunlei Zhang and Jiatong Shi and Hao Zhang and Jianwei Yu and Shinji Watanabe and Dong Yu},
  title = {{Preference Alignment Improves Language Model-Based TTS}},
  booktitle={IEEE International Conference on Acoustics, Speech and Signal Processing (ICASSP)},
  year={2025},
  url={https://doi.org/10.1109/ICASSP49660.2025.10890510}, pages={1--5}, doi={10.1109/ICASSP49660.2025.10890510}
}

@inproceedings{vaswani2017attention,
  author = {Ashish Vaswani and Noam Shazeer and Niki Parmar and Jakob Uszkoreit and Llion Jones and Aidan N. Gomez and Lukasz Kaiser and Illia Polosukhin},
  title = {{Attention Is All You Need}},
  booktitle = {Advances in Neural Information Processing Systems},
  year = {2017},
  url = {https://arxiv.org/abs/1706.03762}
}

@inproceedings{lipman2023flow,
  author = {Yaron Lipman and Ricky T. Q. Chen and Heli Ben-Hamu and Maximilian Nickel and Matt Le},
  title = {{Flow Matching for Generative Modeling}},
  booktitle = {International Conference on Learning Representations},
  year = {2023},
  url = {https://arxiv.org/abs/2210.02747}
}

@article{ho2022cfg,
  author = {Jonathan Ho and Tim Salimans},
  title = {{Classifier-Free Diffusion Guidance}},
  journal = {arXiv preprint arXiv:2207.12598},
  year = {2022},
  url = {https://arxiv.org/abs/2207.12598}
}

@article{park2026perception,
  author = {Joonyong Park and Jerry Li},
  title = {{When Does Predictor-Based RL Align with Human Perception? A Study of Subjective Rewards in Codec-Based Speech Language Models}},
  journal = {arXiv preprint arXiv:2608.31035},
  year = {2026},
  url = {https://arxiv.org/abs/2608.31035}
}

@article{anastassiou2024seed,
  author = {Philip Anastassiou and Jiawei Chen and Jitong Chen and Yuanzhe Chen and Zhuo Chen and Ziyi Chen and Jian Cong and Lelai Deng and Chuang Ding and Lu Gao and Mingqing Gong and Peisong Huang and Qingqing Huang and Zhiying Huang and Yuanyuan Huo and Dongya Jia and Chumin Li and Feiya Li and Hui Li and Jiaxin Li and Xiaoyang Li and Xingxing Li and Lin Liu and Shouda Liu and Sichao Liu and Xudong Liu and Yuchen Liu and Zhengxi Liu and Lu Lu and Junjie Pan and Xin Wang and Yuping Wang and Yuxuan Wang and Zhen Wei and Jian Wu and Chao Yao and Yifeng Yang and Yuanhao Yi and Junteng Zhang and Qidi Zhang and Shuo Zhang and Wenjie Zhang and Yang Zhang and Zilin Zhao and Dejian Zhong and Xiaobin Zhuang},
  title = {{Seed-TTS: A Family of High-Quality Versatile Speech Generation Models}},
  journal = {arXiv preprint arXiv:2406.02430},
  year = {2024},
  url = {https://arxiv.org/abs/2406.02430}
}

@inproceedings{loshchilov2019adamw,
  author = {Ilya Loshchilov and Frank Hutter},
  title = {{Decoupled Weight Decay Regularization}},
  booktitle = {International Conference on Learning Representations},
  year = {2019},
  url = {https://arxiv.org/abs/1711.05101}
}

@misc{deepseek2026v4,
  author = {{DeepSeek-AI}},
  title = {{DeepSeek V4 Preview Release}},
  year = {2026},
  url = {https://api-docs.deepseek.com/news/news260424/}
}

@misc{google2026gemini,
  author = {{Google}},
  title = {{Gemini 3.1 Pro Preview}},
  year = {2026},
  url = {https://ai.google.dev/gemini-api/docs/models/gemini-3.1-pro-preview}
}

@misc{alibaba2026omni,
  author = {{Alibaba Cloud}},
  title = {{Qwen-Omni: Model Studio API Documentation}},
  year = {2026},
  url = {https://www.alibabacloud.com/help/en/model-studio/qwen-omni}
}

@misc{openmoss2026tts,
  author = {{MOSS AI} and {OpenMOSS}},
  title = {{MOSS-TTS-v1.5 Model Card}},
  year = {2026},
  url = {https://huggingface.co/OpenMOSS-Team/MOSS-TTS-v1.5}
}

@misc{amphion2025large,
  author = {{Amphion}},
  title = {{Emilia Dataset: Emilia-Large Release}},
  year = {2025},
  url = {https://huggingface.co/datasets/Amphion/Emilia-Dataset}
}

@misc{guo2022chinese,
  author = {Pengcheng Guo and Shixing Liu},
  title = {{Chinese Speech Pretrained Models}},
  year = {2022},
  url = {https://github.com/TencentGameMate/chinese_speech_pretrain}
}
\end{document}